\documentclass[prd,12pt]{article}
\usepackage{diagbox}
\usepackage{tikz}
\usepackage{amsmath,amssymb,graphicx,multirow,xspace,slashed,array,booktabs}
\usepackage[colorlinks=true,urlcolor=blue,anchorcolor=blue,citecolor=blue,filecolor=blue,linkcolor=blue,menucolor=blue,pagecolor=blue]{hyperref}
\usepackage[compress,numbers]{natbib}
\usepackage{placeins}
\usepackage{subcaption}
\usepackage{booktabs}
\usepackage{blindtext, rotating}
\usepackage{afterpage}
\usepackage{enumitem}
\usepackage{marvosym}
\usepackage{authblk} 
\usepackage{verbatim}
\usepackage{soul} 
\usepackage[normalem]{ulem}
\usepackage{pifont}
\usepackage{booktabs}
\usepackage{bm}
\usepackage{cleveref}
\usepackage{siunitx}
\usepackage{tikz}
\usepackage{tikz-feynman}
\tikzfeynmanset{compat=1.1.0}
\usepackage{cases}
\usepackage{ytableau}
\usepackage{bbm}
\usepackage{blkarray}

\usepackage{floatrow}
\newfloatcommand{capbtabbox}{table}[][\FBwidth]

\usepackage[font=footnotesize,labelfont=bf]{caption}

\usepackage{lineno}

\allowdisplaybreaks

\long\def\symbolfootnote[#1]#2{\begingroup%
\def\thefootnote{\fnsymbol{footnote}}\footnote[#1]{#2}\endgroup}

\allowdisplaybreaks

\makeatletter
	
	\@addtoreset{equation}{section}
\makeatother

\newcommand{\newc}{\newcommand}
\newc{\gsim}{\lower.7ex\hbox{$\;\stackrel{\textstyle>}{\sim}\;$}}
\newc{\lsim}{\lower.7ex\hbox{$\;\stackrel{\textstyle<}{\sim}\;$}}
\newc{\gev}{\,{\rm GeV}}
\newc{\mev}{\,{\rm MeV}}
\newc{\ev}{\,{\rm eV}}
\newc{\kev}{\,{\rm keV}}
\newc{\tev}{\,{\rm TeV}}

\def\ln{\mathop{\rm ln}}

\newc{\mz}{M_Z}
\newc{\mpl}{M_*}
\newc{\mw}{m_{\rm weak}}
\newc{\nr}[1]{N^c_R{}_{#1}}

\usepackage{accents}
\newlength{\dhatheight}

\def\beq{\begin{equation}}
\def\eeq{\end{equation}}
\newcommand{\bea}{\begin{eqnarray}\begin{aligned}}
\newcommand{\eea}{\end{aligned}\end{eqnarray}}
\def\bitem{\begin{itemize}}
\def\eitem{\end{itemize}}

\begin{document}

\baselineskip 0.6cm

\begin{titlepage}

\vspace*{-0.5cm}

\thispagestyle{empty}

\hfill{KYUSHU-HET-395}

\begin{center}

\vskip 1cm

{\Large\bf
Spontaneous CP Violation in Split Supersymmetry
}

\vskip 1.0cm
{\bf Shihwen Hor$^{1,2}$, Fangchao Liu$^{1,2}$, Yuichiro Nakai$^{1,2}$ and Hajime Otsuka$^{3,4}$
\\*[10pt]
$^1${\it \normalsize Tsung-Dao Lee Institute, Shanghai Jiao Tong University, \\
No.~1 Lisuo Road, Pudong New Area, Shanghai, 201210, China} \\*[3pt]
$^2${\it \normalsize School of Physics and Astronomy, Shanghai Jiao Tong University, \\
800 Dongchuan Road, Shanghai, 200240, China} \\*[3pt]
$^3${\it \normalsize Department of Physics, Kyushu University,\\
744 Motooka, Nishi-ku, Fukuoka 819-0395, Japan} \\
$^4${\it \normalsize Quantum and Spacetime Research Institute (QuaSR), Kyushu University, \\
744 Motooka, Nishi-ku, Fukuoka 819-0395, Japan}\\
}

\vskip 1.0cm

\end{center}

\begin{abstract}

We present a supersymmetric framework to solve the strong CP problem via spontaneous CP violation. A $U(1)$ horizontal symmetry ensures that the determinant of the quark mass matrices remains real while allowing a nonzero Cabibbo-Kobayashi-Maskawa (CKM) phase. Supersymmetry (SUSY) protects the strong CP phase from radiative corrections by virtue of the non-renormalization theorem. However, SUSY breaking reintroduces potentially dangerous corrections through flavor-violating soft terms and anomaly mediation. To address this challenge, we consider split SUSY realized in a five-dimensional no-scale supergravity model with Scherk-Schwarz SUSY breaking. The resulting mass hierarchy between heavy scalar superpartners and relatively light gauginos and higgsinos suppresses radiative corrections to the strong CP phase, while the no-scale structure suppresses potentially dangerous contributions from anomaly mediation. We further examine higher-dimensional operators involving the CP-violating fields and derive constraints on their vacuum expectation values. We demonstrate that the strong CP phase can remain below the experimental bound while accommodating the observed CKM phase and a phenomenologically viable supersymmetric spectrum.

\end{abstract}

\flushbottom

\end{titlepage}

\clearpage
\noindent\makebox[\linewidth]{\rule{\textwidth}{1pt}} 
\setcounter{tocdepth}{2}
\hypersetup{linkcolor=black}
\tableofcontents
\hypersetup{linkcolor=blue}
\noindent\makebox[\linewidth]{\rule{\textwidth}{1pt}}

\section{Introduction}
\label{sec:introduction}

The cosmological constant problem, the electroweak hierarchy problem, and the strong CP problem are three major naturalness puzzles in particle physics. While anthropic selection in a landscape of vacua may provide an explanation for the smallness of the cosmological constant and the electroweak scale, no similarly compelling anthropic argument is known for the strong CP problem. The extremely small value of the physical QCD vacuum angle,
\begin{align}
\label{eq:theta}
\bar{\theta}=\theta_{\rm QCD}+\arg\det(M_uM_d) \ ,
\end{align}
where $\theta_{\rm QCD}$ is the coefficient of the QCD topological term and $M_u$ and $M_d$ denote the up- and down-type quark mass matrices, respectively,
remains unexplained. Measurements of the neutron electric dipole moment (EDM) impose the stringent bound $|\bar{\theta}|\lesssim 10^{-10}$
\cite{Baker:2006ts,Pendlebury:2015lrz,Abel:2020pzs},
despite the sizable CP violation observed in the quark sector. This motivates the search for a mechanism that suppresses the strong CP phase.

The best-known approach to the strong CP problem is the Peccei-Quinn (PQ) mechanism
\cite{Peccei:1977hh,Peccei:1977ur}, which dynamically relaxes the QCD vacuum angle to zero through the introduction of the axion
\cite{Weinberg:1977ma,Wilczek:1977pj}. However, the PQ symmetry may be explicitly broken by higher-dimensional operators, particularly those induced by quantum gravity effects, potentially spoiling the solution to the strong CP problem. This is known as the axion quality problem
\cite{Kallosh:1995hi,Banks:2010zn,Witten:2017hdv,Harlow:2018jwu}.
An alternative possibility is to impose CP symmetry at high energies and break it spontaneously
\cite{Nelson:1983zb,Barr:1984qx,Barr:1984fh,Bento:1991ez,Barr:1993hb,Dine:1993qm,Hiller:2001qg,Hiller:2002um,Antusch:2013rla,Vecchi:2014hpa,Dine:2015jga,Evans:2020vil,Cherchiglia:2020kut,Cherchiglia:2021vhe,Valenti:2021rdu,Valenti:2021xjp,Fujikura:2022sot,Girmohanta:2022giy,Asadi:2022vys,Bai:2022nat,Feruglio:2023uof,Nakagawa:2024ddd,Feruglio:2024ytl,Murai:2024alz,Ferro-Hernandez:2024snl,Feruglio:2024dnc,Feruglio:2025ajb,Liu:2025ycm,Hao:2026clc,Aghaie:2026wqw}.
In this approach, CP can be an exact symmetry of the fundamental theory, while its spontaneous breaking generates the observed Cabibbo-Kobayashi-Maskawa (CKM) phase. In particular, CP symmetry can be realized as a discrete gauge symmetry
\cite{Dine:1992ya,Choi:1992xp,McNamara:2022lrw}, which is expected to be protected against explicit breaking by quantum gravity. This provides a potential advantage over the PQ mechanism. The main challenge is then to generate a nonzero CKM phase while keeping the QCD vacuum angle sufficiently small. The Nelson-Barr mechanism
\cite{Nelson:1983zb,Barr:1984qx,Barr:1984fh}
achieves this by introducing additional vectorlike quarks and arranging the quark mass matrices to have real determinants at tree level. Alternatively, horizontal symmetries can constrain the structure of the Yukawa couplings to accommodate a nonzero CKM phase while maintaining real determinants without introducing additional heavy quarks
\cite{Antusch:2013rla,Feruglio:2024ytl}. However, even if the strong CP phase vanishes at tree level, radiative corrections can regenerate an unacceptably large value, potentially spoiling the solution to the strong CP problem.

Supersymmetry (SUSY) provides an attractive framework for suppressing radiative corrections to the strong CP phase
\cite{Barr:1993hb,Dine:1993qm,Hiller:2001qg,Hiller:2002um,Dine:2015jga,Evans:2020vil,Fujikura:2022sot,Feruglio:2023uof,Nakagawa:2024ddd,Feruglio:2024ytl,Feruglio:2025ajb,Liu:2025ycm}. In the exact SUSY limit, the non-renormalization theorem~\cite{Weinberg:1998uv} protects the holomorphic Yukawa couplings from perturbative quantum corrections, allowing the strong CP phase to remain zero even in the presence of spontaneous CP violation (SCPV). However, SUSY breaking can reintroduce dangerous contributions. In particular, flavor-violating squark masses and trilinear couplings can induce complex corrections to the quark mass matrices. Furthermore, anomaly mediation
\cite{Randall:1998uk,Giudice:1998xp}
can generate a complex gluino mass through the $F$-term of the conformal compensator, whose phase directly contributes to the physical strong CP parameter. These effects can spoil the solution to the strong CP problem despite the protection provided by SUSY in the exact limit.

In the present paper, we study a framework for SCPV in split SUSY~\cite{Arkani-Hamed:2004ymt,Giudice:2004tc,Arkani-Hamed:2004zhs}, which is characterized by a large mass hierarchy between heavy scalar superpartners and relatively light gauginos and higgsinos. Although this scenario abandons the conventional SUSY solution to the electroweak hierarchy problem, it preserves gauge coupling unification and provides a viable dark matter (DM) candidate in the form of the lightest neutralino. Heavy scalar superpartners can further suppress proton decay and flavor-changing processes. We exploit the large hierarchy between the scalar and fermionic superpartners to realize SCPV as a solution to the strong CP problem. In particular, the heavy squarks suppress flavor-dependent radiative corrections that would otherwise generate an unacceptably large strong CP phase. However, the mass hierarchy alone is not sufficient to protect the strong CP phase, since a heavy gravitino can induce a sizable anomaly-mediated contribution to the gluino mass. In order to address this issue, we consider a five-dimensional no-scale supergravity model with Scherk-Schwarz SUSY breaking~\cite{Scherk:1979zr,Luty:2002hj}. In this construction, SUSY breaking is induced by the $F$-term of the radion superfield, while the $F$-term of the conformal compensator vanishes at tree level. Quantum corrections stabilize the radion and generate a nonzero compensator $F$-term that remains much smaller than the gravitino mass. The no-scale structure suppresses anomaly mediation, while the resulting split SUSY spectrum suppresses flavor-dependent radiative corrections.

For the SCPV sector, we introduce a $U(1)$ horizontal symmetry that constrains the Yukawa couplings to have real determinants. Two flavon fields acquire complex vacuum expectation values (VEVs), generating a physical CKM phase while maintaining a vanishing strong CP phase at tree level. The stability of the strong CP phase is examined by considering three sources of corrections: higher-dimensional operators, anomaly mediation, and radiative corrections involving SUSY-breaking parameters. Higher-dimensional operators in the Kähler potential can introduce complex phases into the soft SUSY-breaking terms, particularly the gluino mass and the Higgs bilinear interaction. Their contributions are suppressed by powers of the ratios of the flavon VEVs to the cutoff scale. The anomaly-mediated contribution is suppressed by the no-scale structure, while radiative corrections involving flavor-violating squark masses are suppressed by the hierarchy between the scalar and fermionic superpartners. We demonstrate that the strong CP phase can remain below the experimental bound while accommodating the observed CKM phase and a phenomenologically viable SUSY spectrum.

The remainder of the paper is organized as follows. In section~\ref{sec:split}, we introduce the five-dimensional no-scale supergravity model and derive the split SUSY spectrum. Section~\ref{sec:SCPV} discusses SCPV and presents explicit Yukawa textures based on a $U(1)$ horizontal symmetry. In section~\ref{sec:correction}, we evaluate corrections to the strong CP phase from higher-dimensional operators and anomaly mediation as well as radiative effects. The resulting constraints and viable parameter regions are presented in section~\ref{sec:results}. Section~\ref{sec:conclu} is devoted to conclusions and comments on future directions. In appendix~\ref{app:SCPV}, we present a concrete realization of SCPV in the flavon sector. Appendix~\ref{app:yukawa} provides a numerical benchmark demonstrating that the observed quark masses and CKM matrix can be reproduced.

\section{Split supersymmetry}
\label{sec:split}

We construct a split SUSY model based on five-dimensional no-scale supergravity with Scherk-Schwarz SUSY breaking. The model is designed to generate a large hierarchy between scalar superpartners and gauginos while suppressing anomaly mediation, both of which are important for realizing SCPV as a solution to the strong CP problem. SUSY breaking originates from the $F$-term of the radion superfield, whereas the $F$-term of the conformal compensator vanishes at tree level. Quantum corrections stabilize the radion and induce a suppressed compensator $F$-term. An additional SUSY-breaking sector is introduced to cancel the vacuum energy and generate soft SUSY-breaking terms. In the following, we describe the construction and derive the resulting split SUSY spectrum.

\subsection{No-scale limit and radion stabilization}

\begin{figure}
\centering
\includegraphics[width=0.85\linewidth]{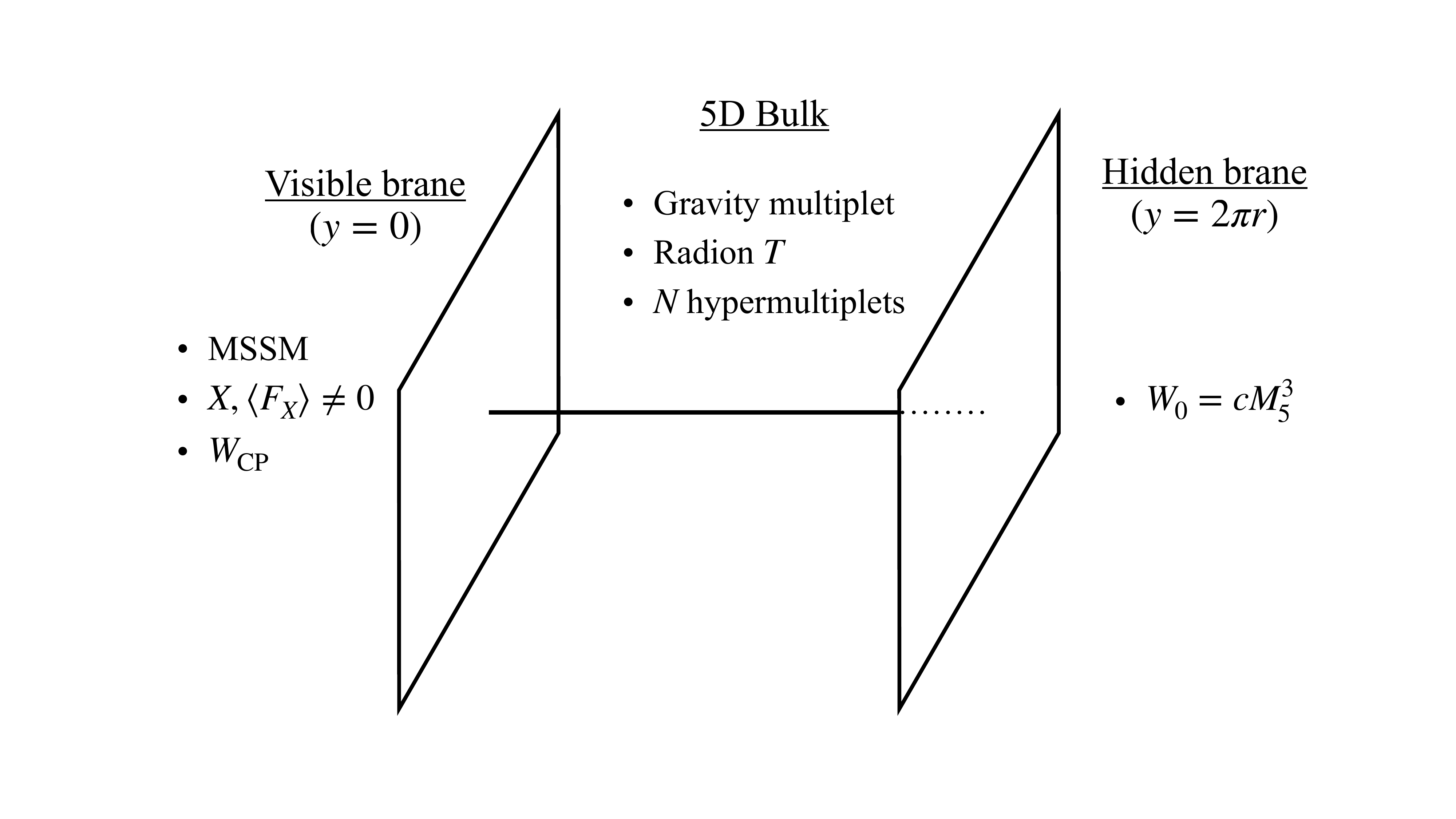}
\vspace{-0.8cm}
\caption{Schematic illustration of the five-dimensional no-scale supergravity model. The MSSM and CP-violating sectors are localized on the visible brane, while a constant superpotential is introduced on the hidden brane.}
\label{fig:5DSUGRA}
\end{figure}

Following Refs.~\cite{Arkani-Hamed:2004ymt,Arkani-Hamed:2004zhs,Luty:2002hj}, we consider a 5D supergravity model compactified on an interval with visible and hidden branes at its boundaries. The superfields of the minimal supersymmetric Standard Model (MSSM) and the CP-violating sector are localized on the visible brane, while a constant superpotential is introduced on the hidden brane. The gravity multiplet and additional hypermultiplets propagate in the bulk, with the latter playing a role in radion stabilization. In the four-dimensional effective description, Scherk-Schwarz SUSY breaking is characterized by a nonvanishing $F$-term of the radion chiral superfield $T=r+\theta^2F_T$, where $r$ denotes the compactification radius. The setup is illustrated in Figure~\ref{fig:5DSUGRA}.

The tree-level effective Lagrangian for the radion superfield $T$ and the chiral conformal compensator $\phi=1+\theta^2F_\phi$ is given by\footnote{The mass dimensions are assigned as $[T]=[r]=-1$, $[F_T]=0$, $[\phi]=0$, and $[F_\phi]=1$.}
\begin{equation}
\label{eq:noScaleL}
\mathcal{L}=
-\int d^4\theta \, M_5^3\phi^\dagger\phi \, (T+T^\dagger)
+
\left[
\int d^2\theta \, cM_5^3\phi^3+\text{h.c.}
\right],
\end{equation}
where $M_5$ is the five-dimensional Planck scale and $c$ is a dimensionless parameter associated with the constant superpotential on the hidden brane. Since CP is assumed to be an exact symmetry at high energies, $c$ is taken to be real. The corresponding tree-level scalar potential is
\begin{equation}
\label{eq:potential}
V_{\rm tree} =
M_5^3
\left[
2r|F_\phi|^2
+
\left(F_T^*F_\phi-3cF_\phi+\text{h.c.}\right)
\right].
\end{equation}
The equations of motion for the auxiliary fields yield
\begin{equation}
\label{eq:Fterms}
F_\phi=0 \, ,
\qquad
F_T=3c^\ast \, ,
\end{equation}
so that SUSY is spontaneously broken by the radion $F$-term, while the conformal compensator $F$-term and the tree-level vacuum energy vanish, as characteristic of the no-scale structure~\cite{Ellis:1983sf,Ellis:1984bm}. The fermionic component of the radion superfield serves as the goldstino and is absorbed by the gravitino through the super-Higgs mechanism. The gravitino mass at tree level is given by
\begin{equation}
\label{eq:gravitinoMass}
m_{3/2}
=
\frac{|c|M_5^3}{M_{\rm Pl}^2}
=
\frac{|c|}{2\pi r}\,,
\end{equation}
where $M_{\rm Pl}$ is the four-dimensional reduced Planck scale
and we have used the relation $M_{\rm Pl}^2=2\pi rM_5^3$.
The gravitino therefore acquires a nonzero mass despite the
vanishing conformal compensator $F$-term at tree level.

The radion remains unstabilized at tree level, as its potential vanishes for any value of the compactification radius. Quantum corrections lift this flat direction through the Casimir energy of bulk fields. In particular, the gravitational contribution arises from a one-loop correction to the effective Kähler potential of the form,
\begin{equation}
\mathcal{L}
\supset
\int d^4\theta
\frac{1}{16\pi^2}
\frac{1}{(T+T^\dagger)^2} \ ,
\end{equation}
which generates
\begin{equation}
\label{eq:CasimirGrav}
V_{\rm grav}
\sim
-
\frac{1}{16\pi^2}
\frac{|c|^2}{r^4} \ .
\end{equation}
The negative gravitational Casimir energy favors smaller compactification radii and cannot stabilize the radion by itself. A competing contribution can arise from $N$ massive hypermultiplets propagating in the bulk,
\begin{equation}
\label{eq:CasimirHyper}
V_{\rm hyper}
\sim
\frac{N}{16\pi^2}
\frac{e^{-Mr}}{r^4} \ ,
\end{equation}
where $M$ represents the hypermultiplet mass. The competition between the attractive gravitational contribution and the repulsive hypermultiplet contribution can stabilize the radion at a finite radius, $r\sim M^{-1}$.
Taking $M$ below the 5D Planck scale $M_5$, the relation $M_{\rm Pl}^2=2\pi rM_5^3$ implies $M_5<M_{\rm Pl}$.

The one-loop corrections modify the auxiliary-field equations of motion and induce a nonvanishing conformal compensator $F$-term. To estimate its magnitude, consider the effective scalar potential including the gravitational contribution,
\begin{equation}
\label{eq:V}
V
\sim
M_5^3
\left[
2r|F_\phi|^2
+
\left(F_T^*F_\phi-3cF_\phi+\text{h.c.}\right)
\right]
- \frac{1}{16\pi^2}
\frac{|F_T|^2}{r^4} \ .
\end{equation}
The equation of motion for $F_T$ gives
\begin{equation}
\label{eq:Fphi}
F_\phi
\sim
\frac{1}{16\pi^2}
\frac{F_T}{M_5^3r^4}
\sim
\frac{\pi^2c^*M_5^9}{M_{\rm Pl}^8}  \ ,
\end{equation}
where we have utilized the tree-level relation $F_T=3c^*$ and the relation $M_{\rm Pl}^2=2\pi rM_5^3$. Note that $c$ is taken to be real, but both $c$ and $c^*$ are retained to keep track of its spurion transformation properties.
Comparing this result with the gravitino mass,
we obtain
\begin{equation}
\label{eq:Fphi_ratio}
\frac{|F_\phi|}{m_{3/2}}
\sim
\pi^2 \left(\frac{M_5}{M_{\rm Pl}}\right)^6
\ll 1 \ .
\end{equation}
The no-scale structure therefore allows a large gravitino mass while keeping the compensator $F$-term parametrically suppressed. However, the Casimir energy gives rise to a negative vacuum energy at the stabilized minimum. To cancel this contribution, an additional SUSY-breaking sector is introduced in the next subsection.

\subsection{Vacuum energy and the SUSY breaking sector }
\label{sec:susy_breaking}

To cancel the negative vacuum energy at the stabilized minimum of Eq.~\eqref{eq:V}, we introduce an additional SUSY-breaking sector localized on the visible brane. This sector contains a chiral superfield $X$ whose nonvanishing $F$-term provides the required positive contribution to the vacuum energy. The magnitude of SUSY breaking is fixed by requiring the total vacuum energy to vanish.
The SUSY-breaking sector is described by the superspace Lagrangian,
\begin{align}
\mathcal{L}_X =
\int d^4\theta \, \phi^\dagger\phi
\left(
X^\dagger X-\frac{(X^\dagger X)^2}{M_5^2}+\cdots
\right)
+\left[
\int d^2\theta \, \phi^3m^2X+\mathrm{h.c.}
\right],
\label{eq:LX}
\end{align}
where $m$ is a mass parameter and is taken to be real. The linear superpotential term induces a nonvanishing $F$-term for $X$, while the quartic Kähler term generates a positive mass squared for its scalar component, stabilizing it near the origin. The higher-dimensional Kähler operators are assumed to be suppressed by $M_5$.
The interactions in the $X$ sector can be restricted by an $R$-symmetry under which $X$ carries charge $2$. This symmetry is imposed only on the visible brane and is explicitly broken by the constant superpotential on the hidden brane. Alternatively, the same interaction structure can be motivated by a spurionic $U(1)$ symmetry under which $X$ and $m$ carry charges $-2$ and $+1$, respectively, allowing the dependence on $X$ through the combinations $X^\dagger X$ and $m^2X$.

To bring the quadratic Kähler term into canonical form, we redefine the chiral superfield as $\hat X=\phi X$. Denoting the scalar component of $\hat X$ by $\mathcal{X}$, the auxiliary component of $\hat X$ is given by $F_{\hat X}=F_X+F_\phi\mathcal{X}$. The Lagrangian can then be rewritten as
\begin{align}
\mathcal{L}_X
={}&
\left(1-\frac{4|\mathcal{X}|^2}{M_5^2}\right)
|F_{\hat X}|^2
+\left[
m^2(F_{\hat X}+2F_\phi\mathcal{X})
+\mathrm{h.c.}
\right]
+\cdots.
\label{eq:LXcomponent}
\end{align}
The equation of motion for $F_{\hat X}^*$ gives
\begin{equation}
\label{eq:FX}
F_{\hat X}
\left(1-\frac{4|\mathcal{X}|^2}{M_5^2}\right)
+m^2=0 \ .
\end{equation}
For $|\mathcal{X}|\ll M_5$, this yields $F_{\hat X}\simeq -m^2$. Eliminating the auxiliary field gives a positive contribution of approximately $m^4$ to the vacuum energy. Requiring this contribution to cancel the negative vacuum energy from the Casimir effect determines
\begin{equation}
m^2\sim\frac{|c|}{4\pi r^2}
=\frac{\pi |c| M_5^6}{M_{\rm Pl}^4} \ .
\end{equation}
Using Eq.~\eqref{eq:Fphi} and the vacuum energy cancellation condition, the conformal compensator $F$-term is estimated as $F_\phi\sim m^4/(cM_5^3)$. The quartic Kähler term generates a positive mass-squared for the scalar component of $\hat X$ of order $m_{\hat X}^2\sim |F_{\hat X}|^2/M_5^2\sim m^4/M_5^2$. The nonvanishing $F_\phi$ induces a linear term in the scalar potential, shifting the minimum of $\hat X$ away from the origin. Minimizing the potential, which contains the quadratic term $4|F_{\hat X}|^2|\mathcal X|^2/M_5^2$ and the linear term $-(2m^2F_\phi\mathcal X+\mathrm{h.c.})$, gives
\begin{equation} \label{eq:XVEV}
\langle\mathcal X\rangle
\sim \frac{M_5^2 F_\phi^*}{m^2}\sim\frac{m^2}{c^*M_5}
\sim \frac{\pi c M_5^5}{|c|M_{\rm Pl}^4} \ ,
\qquad
F_{\hat X}\sim -m^2
\sim -\frac{\pi |c| M_5^6}{M_{\rm Pl}^4} \ .
\end{equation}
The quartic Kähler interaction also generates a mass for the fermionic component $\psi_{\hat X}$. The characteristic mass scales are summarized as
\begin{equation}
m_{3/2}=\frac{|c|M_5^3}{M_{\rm Pl}^2} \ ,
\qquad
m_{\hat X}\sim\frac{\pi |c| M_5^5}{M_{\rm Pl}^4} \ ,
\qquad
m_{\psi_{\hat X}}\sim\frac{\pi^2 |c|^2 M_5^9}{M_{\rm Pl}^8} \ .
\end{equation}
Hereafter, we denote $\hat X$ simply by $X$.

\subsection{SUSY spectrum}

We now turn to the soft SUSY-breaking spectrum.
The MSSM superfields are localized on the visible brane together
with the SUSY-breaking field $X$.
The nonvanishing $F$-term of $X$ generates soft masses for the
MSSM scalars through Kähler potential operators of the form,
\begin{equation}
\label{eq:SquarkMass}
-\int d^4\theta\,
\frac{(C^{\tilde Q})^2}{M_5^2}
X^\dagger X Q^\dagger Q \, ,
\end{equation}
where $Q$ denotes an MSSM matter superfield and
$C^{\tilde Q}$ is a dimensionless coupling.
The resulting scalar masses are estimated as
\begin{equation}
\label{eq:msq}
m_{\tilde Q}
\sim C^{\tilde Q}\frac{|F_X|}{M_5}
\sim C^{\tilde Q}\frac{\pi |c|M_5^5}{M_{\rm Pl}^4}
\sim C^{\tilde Q}m_X \, .
\end{equation}

The gaugino masses are generated by the breaking of $R$ symmetry
through the constant superpotential on the hidden brane.
This breaking is transmitted to the visible brane by bulk
gravitational interactions, giving rise to a finite one-loop
contribution to the gaugino masses.
The corresponding effective operator takes the form,
\begin{equation}
\int d^4\theta\,
\frac{C^{\tilde g}}{16\pi^2}
\frac{c^*}{M_5^3(T+T^\dagger)^2}
\mathcal W^\alpha\mathcal W_\alpha
+\mathrm{h.c.} \, ,
\end{equation}
where $\mathcal W_\alpha$ denotes the gauge field-strength
superfield and $C^{\tilde g}$ is a dimensionless coefficient.
Using $F_T=3c^\ast$, the resulting gaugino masses are estimated as
\begin{equation}
\label{eq:msg}
M_{\tilde g}^{\rm grav}
\sim C^{\tilde g}
\frac{c^*|F_T|^2}{16\pi^2M_5^3r^4}
\sim C^{\tilde g}
\frac{\pi^2|c|^2c^*M_5^9}{M_{\rm Pl}^8} \, .
\end{equation}
These masses are comparable to
$m_{\psi_X}$ for $|c|=\mathcal O(1)$.
Anomaly mediation provides an additional contribution,
\begin{equation}
M_{\tilde g}^{\rm anomaly}
\sim \frac{g^2}{16\pi^2}F_\phi
\sim \frac{g^2}{16\pi^2}
\frac{\pi^2c^*M_5^9}{M_{\rm Pl}^8} \, .
\end{equation}
For $|c|=\mathcal O(1)$, the anomaly-mediated contribution
is suppressed by an additional loop factor relative to
the gravitational contribution.

We next consider the Higgs-sector parameters $\mu, B_\mu$. A supersymmetric mass term of order $M_5$ must be forbidden to obtain a sufficiently small higgsino mass. This can be achieved by imposing an $R$-symmetry under which the Higgs doublets $H_u$ and $H_d$ carry vanishing $R$-charges. The relevant operators are
\begin{equation}
\int d^2\theta \,
C_\mu\frac{m^2X}{M_5^2}H_uH_d \ ,\qquad
\int d^4\theta \,
C_\mu \frac{X^\dagger X}{M_5^2}H_uH_d \  .
\end{equation}
Here, for simplicity, we have taken the dimensionless coefficients of the two operators to be equal and denoted them by $C_\mu$.
These operators generate a Higgs bilinear soft term of order,
\begin{equation}
B_\mu \sim C_\mu\frac{|F_X|^2}{M_5^2}
\sim C_\mu\frac{\pi^2|c|^2M_5^{10}}{M_{\rm Pl}^8}
\sim m_{\hat X}^2 \ ,
\end{equation}
and a supersymmetric Higgs mass,
\begin{equation}
\mu \sim C_\mu\frac{m^4}{M_5^3}
\sim C_\mu\frac{\pi^2|c|^2M_5^9}{M_{\rm Pl}^8}
\sim m_{\psi_X} \sim M_{\tilde g} \ ,
\end{equation}
where the dimensionless coefficients are assumed to be of comparable magnitude with $|c|=\mathcal{O}(1)$. The resulting hierarchy between the Higgs scalar masses and the higgsino mass is consistent with the split SUSY spectrum.

The trilinear scalar couplings arise from higher-dimensional Kähler potential operators of the form,
\begin{equation}
\int d^4\theta \,
C_A\frac{m^2(X^\dagger)^2X}{M_5^6}
Q_i Q_j Q_k \ ,
\end{equation}
where $Q_i$ denote the MSSM chiral superfields forming a gauge-invariant cubic interaction. Expanding around the SUSY-breaking vacuum gives a contribution of order,
\begin{equation}
\label{eq:Aterm}
A \sim
C_A\frac{m^2|F_X|^2\langle X^\dagger\rangle}{M_5^6}
\sim
C_A\frac{\pi^4 c^*|c|^2 M_5^{17}}{M_{\rm Pl}^{16}}
\ll M_{\tilde{g}} \, ,\mu \, ,
\end{equation}
with $C_A$ being a dimensionless coefficient of order unity. The smallness of the trilinear coupling originates from the suppressed displacement of $\langle X\rangle$ from the origin induced by the nonzero $F$-term of the conformal compensator.

\begin{figure}
    \centering
    \includegraphics[width=0.495\linewidth]{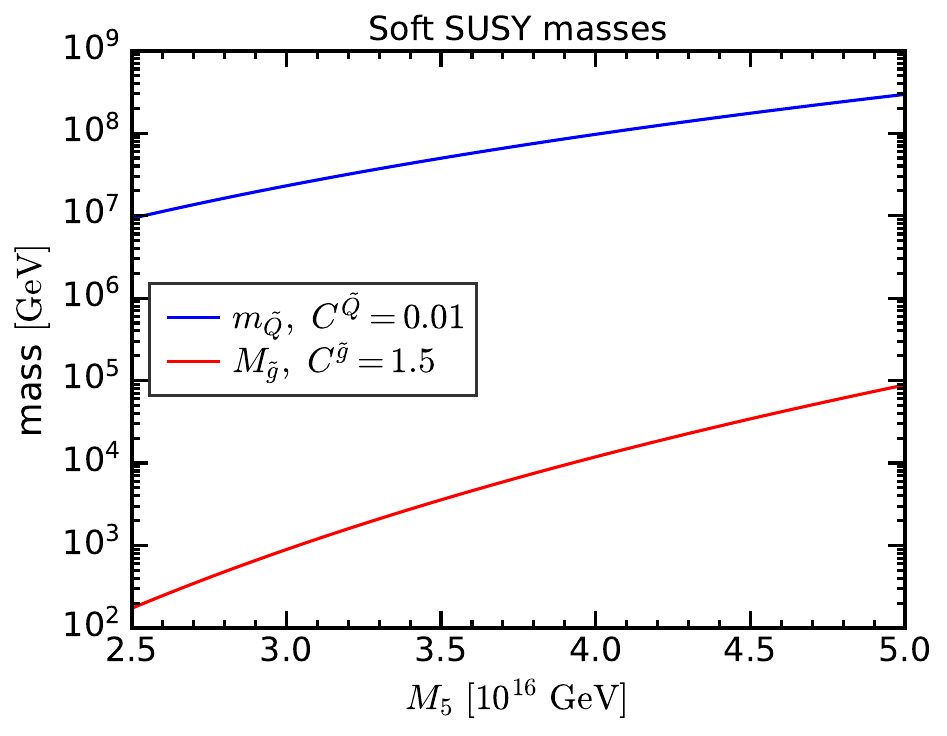}
    \includegraphics[width=0.495\linewidth]{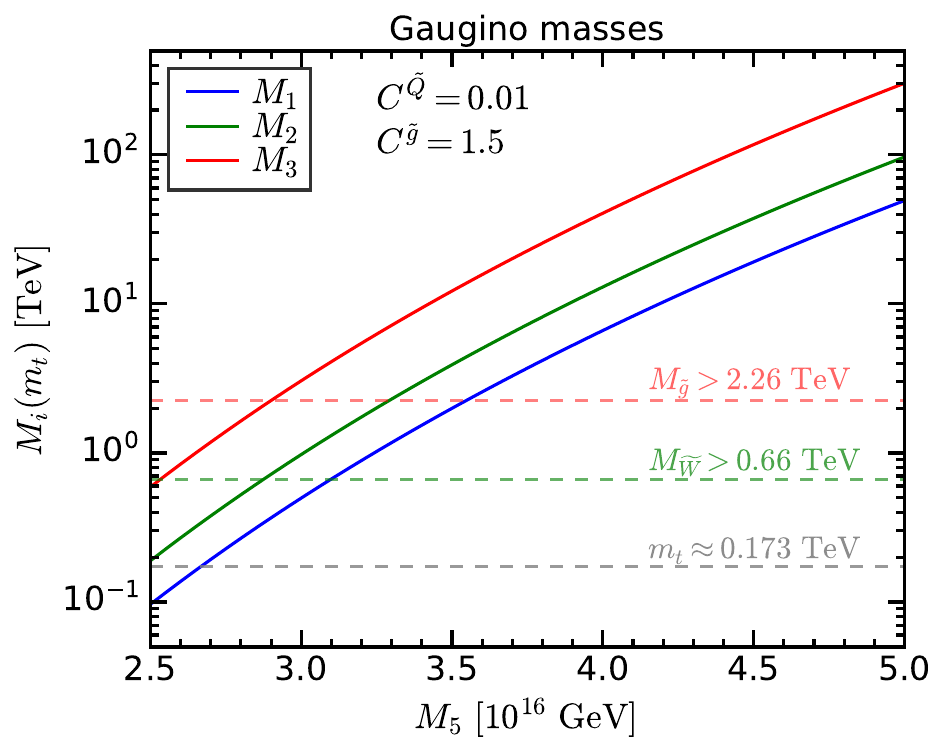}
    \caption{SUSY mass spectrum as a function of the five-dimensional Planck scale $M_5$. The left panel shows the MSSM scalar and gaugino masses evaluated at $M_5$, while the right panel shows the individual gaugino masses evaluated at the top quark mass scale $m_t$ after renormalization group evolution. The red and green dashed lines indicate the current experimental lower bounds on the gluino and wino masses, respectively, while the gray dashed line indicates $m_t$.}
    \label{fig:mass}
\end{figure}

To illustrate the resulting mass hierarchy, we take the five-dimensional Planck scale to be close to the grand unified theory (GUT) scale, $M_5 \sim M_{\rm GUT} \sim 3\times 10^{16} \,\mathrm{GeV}$. The characteristic mass scales are then estimated as
\begin{align}
    m_{3/2} \sim 10^{13} \text{ GeV} & \, , \qquad  m_{\tilde{Q}} \sim (10^8 - 10^{9}) \text{ GeV} \, , \\[1ex]
    m_\text{radion}  \sim (10^7 - 10^{8}) \text{ GeV} & \, , \qquad  M_{\tilde{g}},\mu \sim (10^2-10^3) \text{ GeV} \,  .
\end{align}
Note that even though there is no a priori reason for the gaugino and higgsino masses to lie near the $\sim 100$ GeV scale, this simple estimate places them in the phenomenologically preferred range.
Figure~\ref{fig:mass} shows the SUSY spectrum depending on the 5D Planck scale $M_5$. The left panel depicts the MSSM scalar masses and gaugino masses at $M_5$ generated from Eqs.~\eqref{eq:msq} and \eqref{eq:msg}, respectively. For the range of the scale $M_5$ considered here, the split SUSY spectrum exhibits a mass hierarchy of $\mathcal{O}(10^4)$ between the MSSM scalars and the gauginos. The right panel presents the gaugino masses at the top quark mass scale $m_t$, where we perform the two-loop renormalization group (RG) running for the MSSM gauge couplings from the electroweak scale to $M_5$ and the gaugino masses from $M_5$ to $m_t$. The red and green dashed lines denote the current experimental limits on the gaugino masses: 
the gluino bound is $M_{\tilde{g}}> 2.26~{\rm TeV}$~\cite{CMS:2021beq,ATLAS:2025wln,Greco:2026esx,ParticleDataGroup:2026mpi} and the wino bound is $M_{\widetilde{W}}>660~{\rm GeV}$~\cite{ParticleDataGroup:2026mpi,ATLAS:2022rme,ATLAS:2026hnb}. We take $C^{\tilde{Q}}=0.01$ and $C^{\tilde{g}}=1.5$ to obtain a phenomenologically viable split SUSY mass spectrum~\cite{Giudice:2011cg}. The suppression of $C^{\tilde{Q}}$ is motivated by the requirement of reproducing the observed Higgs boson mass, as discussed in Sec.~\ref{sec:results}. We assume a common suppression of the dimensionless coefficients of the operators generating the soft scalar masses squared. This suppression could arise from an additional mechanism in which the scalar masses are generated radiatively, although its explicit realization is beyond the scope of the present work. For these choices of the coefficients, the experimental bounds on the gaugino masses impose a lower bound on the five-dimensional Planck scale, $M_5\gtrsim 2.9\times10^{16}\,\mathrm{GeV}$.

\section{Spontaneous CP violation}
\label{sec:SCPV}

Having established the split SUSY framework, we now consider the realization of SCPV as a viable solution to the strong CP problem. The essential requirement is to generate a physical CKM phase through complex VEVs of scalar fields, called flavons, while keeping the determinant of the quark mass matrices real. We first discuss the general conditions under which a $U(1)$ horizontal symmetry constrains the holomorphic structure of the Yukawa couplings to satisfy this requirement.
The anomaly cancellation conditions for the gauged horizontal
symmetry are then examined.
We subsequently derive the general structure of the Yukawa matrices
and present two explicit examples with different charge assignments
for the two flavon fields.
Possible corrections to the vanishing strong CP phase will be
examined in the next section.

\subsection{General conditions to solve the strong CP problem}
\label{subsec:conditions}

Following Ref.~\cite{Feruglio:2024ytl}, we assume that CP is an exact symmetry of the fundamental Lagrangian and is spontaneously broken by complex VEVs of the scalar components of two SM-singlet flavon chiral superfields $Z_a$ ($a=1,2$).\footnote{The combination of SCPV and horizontal symmetries in supersymmetric models was also
studied with the aim of alleviating SUSY flavor and CP constraints rather than solving the strong CP problem (see e.g. Refs.~\cite{Aloni:2021wzk,Nakai:2021mha}).}
The presence of two flavon fields allows for a physical relative phase between their VEVs, which can be transmitted to the Yukawa matrices and generate a nonzero CKM phase $\delta_{\rm CKM}$.
The relevant Yukawa sectors in the superpotential are
\begin{equation}
    W_\text{Yuk} = -\bar{u}_iY_{ij}^{u}Q_j H_u + \bar{d}_i Y_{ij}^dQ_jH_d~,
    \label{eq:yukawa}
\end{equation}
where $\bar{u}_i ,\bar{d}_i ,Q_i$ denote the MSSM right-handed up, down and left-handed quarks, and $H_u$ and $H_d$ are the two Higgs doublet chiral superfields. 
To constrain the flavor structure of the Yukawa couplings, we introduce a horizontal $U(1)_F$ symmetry under which the chiral superfields transform as
\begin{align} \label{transformation}
   \bar{u}_i \rightarrow e^{-ik_{\bar{u}_i}\Lambda}\bar{u}_i \, , \quad  &\bar{d}_i\rightarrow e^{-ik_{\bar{d}_i}\Lambda}\bar{d}_i \, ,  \quad Q_i \rightarrow e^{-ik_{Q_i}\Lambda}Q_i \, , \notag \\[1ex]
    H_u\rightarrow e^{-ik_{H_u}\Lambda}H_u \, , \quad &H_d\rightarrow e^{-ik_{H_d}\Lambda} H_d \, , \quad Z_a \rightarrow e^{-ik_{Z_a}\Lambda} Z_a \, .
\end{align}
Here, $\Lambda$ is the transformation parameter and $k_\Phi$ denotes the integer $U(1)_F$ charge of a chiral superfield $\Phi$. Both flavon fields are assigned strictly positive charges, $k_{Z_a}>0$. Introducing the dimensionless flavon fields $z_a \equiv Z_a/M$, where $M$ is the relevant UV cutoff scale, we express the Yukawa couplings as functions of $z_a$, denoted by $Y^q_{ij}(z_a)$ with $q=u,d$. Holomorphy of the superpotential and CP invariance require $Y^q_{ij}(z_a)$ to be holomorphic functions with real coefficients. Assuming regularity at $z_a=0$, the $U(1)_F$ invariance of the Yukawa interactions further restricts these functions to weighted-homogeneous polynomials, with the weights given by the flavon charges $k_{Z_a}$.

To solve the strong CP problem through SCPV, we require
\begin{align}
    \arg\det(Y^u Y^d) = 0 \, .
    \label{eq:theta_tree}
\end{align}
The determinants of the Yukawa matrices are themselves weighted-homogeneous polynomials in $z_a$ and transform as
\begin{equation}
    \det Y^q(e^{-ik_{Z_a}\Lambda}z_a)
    = e^{-id_q\Lambda}\det Y^q(z_a) \, ,
\end{equation}
where $d_q$ denotes the weighted degree of $\det Y^q$. The $U(1)_F$ invariance of the superpotential in Eq.~\eqref{eq:yukawa} determines these degrees as
\begin{align}
    d_u &= -\sum_{i=1}^{3}
    (k_{\bar{u}_i}+k_{Q_i}+k_{H_u}) \, , \notag \\
    d_d &= -\sum_{i=1}^{3}
    (k_{\bar{d}_i}+k_{Q_i}+k_{H_d}) \, .
\end{align}
To ensure that $\det(Y^u Y^d)$ is independent of the complex flavon VEVs, we impose the condition,
\begin{equation}
    d_u+d_d=0 \, .
    \label{eq:total-degree-zero}
\end{equation}
Since all the flavon charges $k_{Z_a}$ are strictly positive, a weighted-homogeneous polynomial of zero degree must be a constant. The product $\det(Y^u Y^d)$ is therefore independent of $z_a$ and is real by virtue of CP invariance. Choosing this constant to be positive ensures that Eq.~\eqref{eq:theta_tree} is satisfied at tree level, irrespective of the complex flavon VEVs. In our framework, no additional heavy quarks are introduced, and both $\det Y^u$ and $\det Y^d$ are non-vanishing polynomials in $z_a$. Their weighted degrees are therefore necessarily non-negative. Consequently, the condition in Eq.~\eqref{eq:total-degree-zero} implies
\begin{equation}
    d_u=d_d=0 \, .
    \label{eq:ZeroDegreeCond}
\end{equation}
Each Yukawa determinant is independently a real constant,
although individual entries of the Yukawa matrices can depend
on the complex flavon VEVs.

\subsection{Anomalies}

The introduced horizontal $U(1)_F$ symmetry can be either global or gauged. If $U(1)_F$ is a global symmetry, higher-dimensional operators that explicitly break the symmetry may arise from quantum gravity effects and potentially spoil the solution to the strong CP problem. Gauging $U(1)_F$ avoids this issue but requires anomaly cancellation. The mixed anomalies involving $U(1)_F$ and the SM gauge groups, $U(1)_F \times SU(3)_c^2$, $U(1)_F \times SU(2)_L^2$, $U(1)_F \times U(1)_Y^2$ and $U(1)_F^2 \times U(1)_Y$, must vanish, leading to the conditions,
\begin{align}
    &\sum_i (2k_{Q_i}+k_{\bar{u}_i}+k_{\bar{d}_i})=0 \, ,
    \label{AnomalySU(3)} \\
    &\sum_i (3k_{Q_i}+k_{L_i})
    +(k_{H_u}+k_{H_d})=0 \, , \\
    &3(k_{H_u}+k_{H_d})
    +\sum_i(k_{Q_i}+3k_{L_i}+8k_{\bar{u}_i}
    +2k_{\bar{d}_i}+6k_{\bar{e}_i})=0 \, , \\
    &(k_{H_u}^2-k_{H_d}^2)
    +\sum_i(k_{Q_i}^2-k_{L_i}^2-2k_{\bar{u}_i}^2
    +k_{\bar{d}_i}^2+k_{\bar{e}_i}^2)=0 \, .
\end{align}
The cubic $U(1)_F$ anomaly and the mixed gravitational anomaly can be canceled by introducing additional SM-singlet chiral superfields. We assume that the scalar components of these superfields have vanishing VEVs so that they do not affect the tree-level structure of the Yukawa matrices.

Combining the $U(1)_F \times SU(3)_c^2$ anomaly cancellation condition in Eq.~\eqref{AnomalySU(3)} with the condition $d_u+d_d=0$ in Eq.~\eqref{eq:total-degree-zero}, we obtain
\begin{equation}
    k_{H_u}+k_{H_d}=0 \, .
    \label{eq:anomalyfreeH}
\end{equation}
The Higgs bilinear $H_uH_d$ is therefore neutral under $U(1)_F$, so that the horizontal symmetry does not forbid the $\mu$ term in the superpotential. Since the two Higgs doublets carry opposite hypercharges, the $U(1)_F$ generator can be redefined by adding a suitable multiple of the hypercharge generator. Without loss of generality, we can therefore choose $k_{H_u}=k_{H_d}=0$.

\subsection{Patterns of Yukawa matrices}
\label{sec:yukawa_pattern}

We now examine the general structure of the Yukawa matrices satisfying the conditions derived in the previous subsections. To accommodate nonzero masses for all six quarks, we require
\begin{equation}
    \det Y^q(z_a)=\text{constant}\neq 0 \, ,
    \qquad q=u,d \, .
\end{equation}
Since the determinant is independent of $z_a$, it must remain nonzero even at $z_a=0$. This implies that each Yukawa matrix contains at least three nonvanishing constant entries, with one in each row and column. By appropriately relabeling the quark superfields, these entries can be arranged along the diagonal in both the up- and down-type Yukawa matrices.\footnote{With $k_{H_u}=k_{H_d}=0$, a nonvanishing constant entry requires the charges of the corresponding left- and right-handed quarks to sum to zero. Keeping the generation labels of $Q_i$ fixed, we can relabel $\bar{u}_i$ and $\bar{d}_i$ separately so that $k_{\bar{u}_i}=k_{\bar{d}_i}=-k_{Q_i}$ for all the three generations. Both Yukawa matrices can thus be written in the same form.}
Defining $p_i\equiv k_{Q_i}$, the general structure of the Yukawa matrices is then given by
\begin{equation}
    Y^q =
    \begin{pmatrix}
        Y_{11}^{q,(0)} & Y_{12}^{q,(p_1-p_2)}
                       & Y_{13}^{q,(p_1-p_3)} \\
        Y_{21}^{q,(p_2-p_1)} & Y_{22}^{q,(0)}
                       & Y_{23}^{q,(p_2-p_3)} \\
        Y_{31}^{q,(p_3-p_1)} & Y_{32}^{q,(p_3-p_2)}
                       & Y_{33}^{q,(0)}
    \end{pmatrix},
\end{equation}
where $Y_{ij}^{q,(n)}$ denotes a weighted-homogeneous polynomial of degree $n$. Since both flavon charges are strictly positive, entries with negative weighted degrees vanish, while those with zero weighted degree are real constants. The flavor structure is therefore determined by only two independent charge differences, which can be chosen as $p_1-p_2$ and $p_2-p_3$, together with the flavon charges. In the following, we present two explicit examples of this construction.

\subsubsection{Example 1}
\label{example1}

The $U(1)_F$ symmetry is spontaneously broken by the flavon VEVs, which can be parametrized as
\begin{align}
    \langle Z_1\rangle = \lambda_1 M \, , \qquad
    \langle Z_2\rangle = \lambda_2 M e^{i\beta} \, ,
\end{align}
where $M$ is the UV cutoff scale introduced earlier, which can be identified with $M_5$ in our framework, and $\lambda_1$ and $\lambda_2$ are positive dimensionless parameters. We have used the $U(1)_F$ transformation to make $\langle Z_1\rangle$ real and positive, leaving $\beta$ as the only independent CP-violating phase in the flavon VEVs.

In the first example, we choose the quark and flavon charges as\footnote{The charge assignments are chosen to accommodate the observed quark masses and mixing angles while ensuring sufficient suppression of the higher-dimensional operators discussed in Sec.~\ref{subsec:high}.}
\begin{align}
    -k_{Q_{i=1,2,3}} =
    k_{\bar{u}_{i=1,2,3}} =
    k_{\bar{d}_{i=1,2,3}} = (-9,0,6)  \, , \qquad
    k_{Z_1}=3 \, , \quad k_{Z_2}=5 \, .
\end{align}
The resulting Yukawa matrices take the form,
\begin{align}
\label{Y_example1}
    Y^q =
    \begin{pmatrix}
        c^q_{11} & a^q_{12}\lambda_1^3 &
        a^q_{13}\lambda_1^5+b^q_{13}\lambda_2^3e^{3i\beta} \\
        0 & c^q_{22} & a^q_{23}\lambda_1^2 \\
        0 & 0 & c^q_{33}
    \end{pmatrix} \, ,
\end{align}
where $q=u,d$, and all the coefficients $c^q_{ii}$, $a^q_{ij}$, and $b^q_{13}$ are real by virtue of CP invariance. The upper-triangular structure of the Yukawa matrices ensures that their determinants are real and independent of $\beta$. The strong CP phase therefore vanishes at tree level for an appropriate choice of the signs of the diagonal entries. In contrast, the $(1,3)$ entries receive contributions from both flavon fields, allowing the phase $\beta$ to generate a nonzero
CKM phase $\delta_{\rm CKM}$. The strong CP problem can thus be solved without suppressing CP violation in the quark sector.

Our aim here is to address the strong CP problem, which otherwise requires the strong CP phase to be smaller than $\mathcal{O}(10^{-10})$, rather than to explain the observed quark flavor hierarchy. We hence allow hierarchical values of the real coefficients in the Yukawa matrices. In appendix~\ref{app:yukawa}, we present an explicit numerical benchmark demonstrating that the Yukawa textures in Eq.~\eqref{Y_example1} reproduce the observed quark masses and CKM matrix with off-diagonal coefficients of order unity at the scale $M_5$.

\subsubsection{Example 2}

In the second example, we consider a different charge assignment while keeping the same parametrization of the flavon VEVs. The quark and flavon charges are chosen as
\begin{align}
    -k_{Q_{i=1,2,3}} =
    k_{\bar{u}_{i=1,2,3}} =
    k_{\bar{d}_{i=1,2,3}} = (-8,0,6) \, , \qquad
    k_{Z_1}=2 \, , \quad k_{Z_2}=7 \, .
\end{align}
The resulting Yukawa matrices take the form,
\begin{align}
    Y^q =
    \begin{pmatrix}
        c^q_{11} & a^q_{12}\lambda_1^4 &
        a^q_{13}\lambda_1^7+b^q_{13}\lambda_2^2e^{2i\beta} \\
        0 & c^q_{22} & a^q_{23}\lambda_1^3 \\
        0 & 0 & c^q_{33}
    \end{pmatrix} \, ,
\end{align}
where all coefficients are again real by virtue of CP invariance. As in the first example, the upper-triangular structure ensures that the strong CP phase vanishes at tree level, while the complex contributions to the $(1,3)$ entries allow for a nonzero CKM phase. The two examples illustrate how different horizontal charge assignments can realize SCPV as a solution to the strong CP problem.

\section{Corrections to $\bar \theta$}
\label{sec:correction}

The horizontal symmetry ensures that the strong CP phase vanishes at tree level despite the presence of complex flavon VEVs. Although the non-renormalization theorem protects the holomorphic Yukawa couplings in the exact SUSY limit, SUSY breaking can reintroduce a nonzero strong CP phase. In this section, we examine three sources of corrections: higher-dimensional operators involving the flavon fields, anomaly mediation and radiative corrections involving soft SUSY-breaking parameters. The resulting strong CP phase can be written as
\begin{equation}
    \bar{\theta}
    = \delta\bar{\theta}_{\rm high}
    + \delta\bar{\theta}_{\rm anomaly}
    + \delta\bar{\theta}_{\rm radiative} \, .
\end{equation}
The first contribution is suppressed by powers of the ratios of the flavon VEVs to the UV cutoff scale, while the latter two are suppressed by the no-scale structure and the large mass hierarchy between scalar and fermionic superpartners, respectively. We evaluate these contributions individually and require each of them to satisfy the experimental bound $|\bar{\theta}|\lesssim 10^{-10}$ without relying on cancellations among them.

\subsection{Higher-dimensional operators}
\label{subsec:high}

Since both flavon fields carry positive $U(1)_F$ charges, no nontrivial holomorphic $U(1)_F$ invariant can be constructed solely from these fields. The horizontal symmetry therefore protects the holomorphic structure of the superpotential against potentially dangerous corrections involving the complex flavon VEVs. However, the same protection does not extend to the K\"ahler potential, which can contain both flavon fields and their Hermitian conjugates. In particular, the combination,
\begin{equation}
    \frac{Z_1^m (Z_2^\dagger)^n}{M_5^{m+n}}
    \label{eq:flavon_invariant}
\end{equation}
is invariant under $U(1)_F$ if
\begin{equation}
\label{mncondition}
    m k_{Z_1} = n k_{Z_2} \, ,
\end{equation}
where $m$ and $n$ are positive integers. The leading contribution of this type corresponds to the smallest positive integers satisfying this condition. After SCPV, the combination in Eq.~\eqref{eq:flavon_invariant} acquires a complex VEV
given by $\lambda_1^m\lambda_2^n e^{-in\beta}$. Inserting this combination into the K\"ahler potential
operators introduced in Sec.~\ref{sec:split}, we obtain higher-dimensional operators of the form,
\begin{align}
\label{eqs:generalhighdoperator}
    \mathcal{L} \supset \int d^4\theta \,
    \frac{Z_1^m (Z_2^\dagger)^n}{M_5^{m+n}}
    \bigg[
        &\frac{D_{ij}^{\tilde Q}}{M_5^2}
        X^\dagger X Q_i^\dagger Q_j
        + \frac{D^{\tilde g}}{16\pi^2}
        \frac{c^*}{M_5^3(T+T^\dagger)^2}
        W^\alpha W_\alpha
        \notag\\
        &+ D_B \frac{X^\dagger X}{M_5^2} H_u H_d
        + D_{ijk}^{A} \frac{m^2(X^\dagger)^2X}{M_5^6}
        Q_i Q_j Q_k
    \bigg]
    + \mathrm{h.c.} \, ,
\end{align}
where $Q_i$ collectively denote the MSSM chiral superfields and $D_{ij}^{\tilde Q}$, $D^{\tilde g}$, $D_B$ and $D_{ijk}^{A}$ are real dimensionless coefficients. Since the flavon combination is neutral under $U(1)_F$, the products $Q_i^\dagger Q_j$ and $Q_i Q_j Q_k$ must be invariant under both the SM gauge symmetries and the horizontal $U(1)_F$ symmetry. Additional operators can be obtained by replacing the flavon combination with its complex conjugate, with independent real coefficients whenever the resulting operators are not related by Hermitian conjugation. The higher-dimensional operators generate corrections to the parameters of the SUSY spectrum after SCPV. Assuming comparable dimensionless coefficients, we estimate the corrections as
\begin{align}
    &(\delta m_{\tilde Q}^2)_{ij}
    \sim \lambda_1^m\lambda_2^n
    \left(
        D_{ij}^{\tilde Q} e^{-in\beta}
        + D_{ji}^{\tilde Q} e^{in\beta}
    \right)m_{\tilde Q}^2
    \quad (i\neq j) \, , \notag \\[1ex]
    &\delta M_{\tilde g}
    \sim D^{\tilde g}\lambda_1^m\lambda_2^n
    e^{-in\beta} M_{\tilde g} \, , \qquad
    \delta A_{ijk}
    \sim D_{ijk}^{A}\lambda_1^m\lambda_2^n
    e^{-in\beta} A_{ijk} \, , \notag \\[1ex]
    &\delta\mu
    \sim D_B\lambda_1^m\lambda_2^n
    e^{-in\beta}\mu \, , \qquad
    \delta B_\mu
    \sim D_B\lambda_1^m\lambda_2^n
    e^{-in\beta} B_\mu \, .
    \label{eq:high_dim_corrections}
\end{align}
Here, we display only the operators involving the flavon combination in Eq.~\eqref{eq:flavon_invariant}. Additional flavor-dependent operators involving $U(1)_F$-charged combinations of the MSSM superfields will be discussed below.

Among the corrections in Eq.~\eqref{eq:high_dim_corrections}, those to $M_{\tilde g}$ and $B_\mu$ are important, as the induced phases contribute to the strong CP phase without additional loop suppression. In the presence of the gluino, the strong CP phase is given by
\begin{equation}
    \bar{\theta}
    = \theta_{\rm QCD}
    + \arg\det(M_u M_d)
    + 3\arg(M_{\tilde g}) \, .
\end{equation}
While the phase of the gluino mass enters $\bar{\theta}$ directly, the phase of $B_\mu$ contributes through the
VEVs of the MSSM Higgs fields. The Higgs potential contains the bilinear term,
\begin{equation}
    V \supset -(B_\mu H_u H_d + {\rm h.c.}) \, .
\end{equation}
Parametrizing the neutral Higgs VEVs as $\langle H_u^0\rangle = v_u e^{i\theta_u}$ and $\langle H_d^0\rangle = v_d e^{i\theta_d}$, the bilinear contribution to the potential is written as
\begin{equation}
    V_B = -2|B_\mu|v_uv_d
    \cos\left(\arg(B_\mu)+\theta_u+\theta_d\right) \, .
\end{equation}
Minimization of the tree-level Higgs potential with respect to the phases yields $\theta_u+\theta_d=-\arg(B_\mu)$ modulo $2\pi$. For three generations of SM quarks, the phase of the quark mass determinant is given by
\begin{equation}
    \arg\det(M_uM_d)
    = \arg\det(Y^uY^d)+3(\theta_u+\theta_d) \, .
\end{equation}
Since $\theta_{\rm QCD}=0$ and $\arg\det(Y^uY^d)=0$ in the CP basis, the resulting contribution to the strong CP phase is
\begin{equation}
    \delta\bar{\theta}_{\rm high}
    = 3\arg(M_{\tilde g})-3\arg(B_\mu) \, .
\end{equation}
Using the estimates in Eq.~\eqref{eq:high_dim_corrections}, and assuming comparable dimensionless coefficients for the higher-dimensional operators as well as an $\mathcal{O}(1)$ CP-violating phase, we obtain the requirement,
\begin{equation}
    |\delta\bar{\theta}_{\rm high}|
    \sim 3\lambda_1^m\lambda_2^n
    \lesssim 10^{-10} \, .
    \label{eq:theta_high}
\end{equation}
For the two examples presented in Sec.~\ref{sec:SCPV}, the lowest-dimensional flavon combinations correspond to $(m,n)=(5,3)$ and $(7,2)$, respectively.
The resulting upper bounds are $\lambda_{1,2}\lesssim 0.05$ for the first example and $\lambda_{1,2}\lesssim 0.07$ for the second (see Fig.~\ref{fig:theta_high} in Sec.~\ref{sec:results}).

The horizontal $U(1)_F$ symmetry allows flavor-dependent operators whose structure depends on the charge assignments of the MSSM superfields. To illustrate their effects, we consider the first example in Sec.~\ref{sec:SCPV}, with $-k_{Q_{i=1,2,3}}=k_{\bar{u}_{i=1,2,3}} =k_{\bar{d}_{i=1,2,3}}=(-9,0,6)$, $k_{Z_1}=3$, $k_{Z_2}=5$ and $k_{H_u}=k_{H_d}=0$.
The K\"ahler potential contains flavor-dependent operators of the form,
\begin{align}
    K \supset
    &\ c_{12}^Q\frac{Z_1^3}{M_5^3}Q_1^\dagger Q_2
    +c_{23}^Q\frac{Z_1^2}{M_5^2}Q_2^\dagger Q_3
    +\left(
        c_{13}^Q\frac{Z_2^3}{M_5^3}
        +d_{13}^Q\frac{Z_1^5}{M_5^5}
    \right)Q_1^\dagger Q_3
    \notag\\[1ex]
    &+c_{12}^{\bar q}\frac{(Z_1^\dagger)^3}{M_5^3}
    \bar q_1^\dagger\bar q_2
    +c_{23}^{\bar q}\frac{(Z_1^\dagger)^2}{M_5^2}
    \bar q_2^\dagger\bar q_3
    +\left(
        c_{13}^{\bar q}\frac{(Z_2^\dagger)^3}{M_5^3}
        +d_{13}^{\bar q}\frac{(Z_1^\dagger)^5}{M_5^5}
    \right)\bar q_1^\dagger\bar q_3
    +{\rm h.c.} \, ,
\end{align}
where $q=u,d$ and $c_{ij}^{Q,\bar q}, d_{ij}^{Q,\bar q}$ are real dimensionless coefficients. After SCPV, these operators generate complex off-diagonal entries in the K\"ahler metrics of the quark superfields. In the exact SUSY limit, however, canonical normalization of the quark superfields does not modify the phase of the Yukawa determinants, since the K\"ahler metrics are Hermitian and positive definite. The strong CP phase thus remains vanishing. In the presence of SUSY breaking, analogous operators involving the SUSY-breaking field $X$ generate flavor-violating squark masses. The K\"ahler potential contains
\begin{align}
\label{susy_higher}
    K \supset
    &\ \frac{X^\dagger X}{M_5^2}\bigg[
    C_{12}^Q\frac{Z_1^3}{M_5^3}Q_1^\dagger Q_2
    +C_{23}^Q\frac{Z_1^2}{M_5^2}Q_2^\dagger Q_3
    +\left(
        C_{13}^Q\frac{Z_2^3}{M_5^3}
        +D_{13}^Q\frac{Z_1^5}{M_5^5}
    \right)Q_1^\dagger Q_3
    \notag\\[1ex]
    &+C_{12}^{\bar q}\frac{(Z_1^\dagger)^3}{M_5^3}
    \bar q_1^\dagger\bar q_2
    +C_{23}^{\bar q}\frac{(Z_1^\dagger)^2}{M_5^2}
    \bar q_2^\dagger\bar q_3
    +\left(
        C_{13}^{\bar q}\frac{(Z_2^\dagger)^3}{M_5^3}
        +D_{13}^{\bar q}\frac{(Z_1^\dagger)^5}{M_5^5}
    \right)\bar q_1^\dagger\bar q_3
    +{\rm h.c.}\bigg] \, ,
\end{align}
where $C_{ij}^{Q,\bar q}$ and $D_{ij}^{Q,\bar q}$ are real dimensionless coefficients.
The resulting off-diagonal entries of the squark
mass-squared matrices are estimated as\footnote{Here, the dimensionless
coefficients of the higher-dimensional operators in Eq.~\eqref{susy_higher} are assumed to be comparable to those of the corresponding leading operators in Eq.~\eqref{eq:SquarkMass}, and their ratios are omitted for clarity.}
\begin{align}
    &(\delta m_{\tilde Q,\tilde{\bar q}}^2)_{12}
    \sim 
    \lambda_1^3 m_{\tilde Q}^2 \, , \qquad
    (\delta m_{\tilde Q,\tilde{\bar q}}^2)_{23}
    \sim 
    \lambda_1^2 m_{\tilde Q}^2 \, ,
    \notag\\[1ex]
    &(\delta m_{\tilde Q}^2)_{13}
    \sim 
        \left(\lambda_2^3 e^{3i\beta}
        +\lambda_1^5 \right)
    m_{\tilde Q}^2 \, , \qquad
    (\delta m_{\tilde{\bar q}}^2)_{13}
    \sim 
        \left( \lambda_2^3 e^{-3i\beta}
        +\lambda_1^5 \right)
    m_{\tilde Q}^2 \, .
\end{align}
The complex off-diagonal entries of squark mass-squared matrices can induce a nonzero strong CP phase through radiative corrections, as discussed in Sec.~\ref{subsec:radiative} (see Eqs.~\eqref{eq:theta_g2} and \eqref{eq:theta_q2}).

\subsection{Anomaly mediation}
\label{subsec:anomaly}

Anomaly mediation generates additional contributions to the gaugino masses through the $F$-term of the conformal compensator~\cite{Randall:1998uk,Giudice:1998xp}. Then, a CP-violating phase of $F_\phi$ can induce a complex gluino mass at the one-loop level, giving rise to a correction to the strong CP phase~\cite{Dine:2015jga}. In the present setup, the no-scale structure ensures that $F_\phi$ vanishes at tree level despite SUSY breaking by the radion $F$-term. Although quantum corrections generate a nonzero $F_\phi$, its magnitude is parametrically suppressed relative to the gravitino mass, as discussed in Sec.~\ref{sec:split}. In what follows, we investigate how CP violation in the flavon sector is transmitted to $F_\phi$ and estimate the resulting anomaly-mediated contribution to the strong CP phase.

The SCPV sector is localized on the visible brane and the relevant part of the tree-level Lagrangian is given by
\begin{equation}
\label{eq:TreeLag}
    \mathcal{L}_{\rm tree}
    = -\int d^4\theta\,\phi^\dagger\phi
    \left[M_5^3(T^\dagger+T)-\Omega_{\rm CP}\right]
    + \left[
    \int d^2\theta\,\phi^3
    \left(cM_5^3+W_{\rm CP}\right)
    + \text{h.c.}
    \right] \, ,
\end{equation}
where $\Omega_{\rm CP}$ and $W_{\rm CP}$ are the K\"ahler potential and superpotential of the SCPV sector, respectively. We first examine the effects arising from the superpotential. Assuming that the SCPV sector respects an exact $R$ symmetry in the global SUSY limit, we consider a superpotential of the form,
\begin{equation}
    W_{\rm CP}=\sum_a S_a f_a(Z_j) \, ,
\end{equation}
where $S_a$ are driving fields with $R[S_a]=2$, while $Z_j$ are flavon fields with $R[Z_j]=0$. An explicit realization of the SCPV sector with this superpotential structure is presented in appendix~\ref{app:SCPV}. In the global SUSY limit, the vacuum is assumed to satisfy
\begin{equation}
\label{eq:GlobleSUSYvac}
    \langle S_a\rangle=0 \, , \quad
    f_a(\langle Z_j\rangle)=0 \, , \quad
    W_{\rm CP}(\langle S_a\rangle,\langle Z_j\rangle)=0 \, .
\end{equation}
The flavon fields acquire complex VEVs that spontaneously break CP, and their characteristic magnitude defines the SCPV scale $\Lambda_{\rm CP}$.

A nonzero $F_\phi$ acts as an $R$-symmetry-breaking spurion in the visible sector. The compensator dependence of the superpotential generates tadpole terms
for the $R$-charged driving fields $S_a$, shifting their
VEVs away from the origin at linear order in $F_\phi$.
To estimate the induced shifts $\delta S_a$, we
parameterize the holomorphic functions $f_a$ as
\begin{equation}
\label{eq:fa}
    f_a(Z_j)
    = \sum_\alpha \kappa_{a\alpha}
    \frac{\hat{\mathcal{O}}_\alpha(Z_j)}
    {M_5^{n_\alpha-2}} \, ,
\end{equation}
where $\hat{\mathcal{O}}_\alpha(Z_j)$ represents a holomorphic monomial of degree $n_\alpha$ in the $R$-neutral flavon
fields $Z_j$, and $\kappa_{a\alpha}$ are real dimensionless
coefficients by virtue of CP invariance.
To make the compensator dependence explicit, we perform the superfield redefinitions,
\begin{equation}
    \hat S_a=\phi S_a \, , \quad
    \hat Z_j=\phi Z_j \, ,
\end{equation}
which canonically normalize the leading K\"ahler terms. Then, the superpotential term takes the form,
\begin{equation}
    \phi^3 W_{\rm CP}
    = \sum_{a,\alpha}
    \phi^{2-n_\alpha}\kappa_{a\alpha}\hat S_a
    \frac{\hat{\mathcal{O}}_\alpha(\hat Z_j)}
    {M_5^{n_\alpha-2}} \, .
\end{equation}
Expanding the conformal compensator as $\phi=1+\theta^2 F_\phi$ and performing the superspace integration yields the following contribution to the scalar potential at linear order in $F_\phi$:
\begin{equation}
    V^{(\phi)}
    = -\left[
    F_\phi\sum_a S_a g_a(Z_j)
    + \text{h.c.}
    \right] \, ,
\end{equation}
where
\begin{equation}
\label{eq:ga}
    g_a(Z_j)
    = \sum_\alpha (2-n_\alpha)\kappa_{a\alpha}
    \frac{\hat{\mathcal{O}}_\alpha(Z_j)}
    {M_5^{n_\alpha-2}} \, .
\end{equation}
This contribution generates tadpole terms for the driving fields $S_a$ once the flavon fields acquire nonzero VEVs. At the supersymmetric vacuum specified in Eq.~\eqref{eq:GlobleSUSYvac}, the functions $f_a$ vanish, whereas $g_a$ generally remain nonzero because the individual monomials enter $g_a$ with different weights. The degrees $n_\alpha$ depend on the charge assignments of the flavon fields, and we consider the case in which $n_\alpha>2$. Denoting the lowest degree of the monomials in $g_a$ by $n_*$, we estimate $|g_a|\sim \Lambda_{\rm CP}^{n_*}/M_5^{n_*-2} \lesssim \Lambda_{\rm CP}^2$. For instance, $n_*=6$ in the explicit model presented in appendix~\ref{app:SCPV}.

The driving fields $S_a$ are stabilized at the origin in the SUSY limit by the scalar potential terms $\sum_j|\partial W_{\rm CP}/\partial Z_j|^2$. Including the tadpole terms induced by $F_\phi$, the relevant scalar potential takes the schematic form,
\begin{equation}
\label{eq:TadpoleS}
    V_S \simeq
    \sum_a m_S^2|S_a|^2
    -\left[
    F_\phi\sum_a S_a g_a(Z_j)
    +\text{h.c.}
    \right] \, ,
\end{equation}
where the characteristic mass scale of the driving fields is estimated as
\begin{equation}
    m_S^2\sim \Lambda_{\rm CP}^2
    \left(\frac{\Lambda_{\rm CP}}{M_5}\right)^{2n_*-4}.
\end{equation}
Minimizing the scalar potential with respect to $S_a$ yields the induced VEV shifts,
\begin{equation}
\label{eq:dSa}
    \delta S_a \sim
    F_\phi^*\frac{[g_a(Z_j)]^*}{m_S^2},
    \qquad
    |\delta S_a|\sim |F_\phi|
    \left(\frac{\Lambda_{\rm CP}}{M_5}\right)^{2-n_*}.
\end{equation}
Since $g_a$ is a holomorphic function of the flavon fields, their complex VEVs can induce CP-violating phases in $\delta S_a$. The shifts in the flavon VEVs arise at quadratic order in $F_\phi$ and can be estimated as
\begin{equation}
    |\delta Z_j|
    \lesssim
    \frac{|F_\phi|^2}{\Lambda_{\rm CP}}
    \left(\frac{\Lambda_{\rm CP}}{M_5}\right)^{4-2n_*}.
\end{equation}
The flavon VEVs can thus be approximated by their supersymmetric values when evaluating the effects at linear order in $F_\phi$.

We next investigate the effects arising from the K\"ahler potential. Let $Z^I=(S_a,Z_j)$ collectively represent the chiral superfields in the SCPV sector, and define the K\"ahler metric as
\begin{equation}
    G_{I\bar J}=\partial_I\partial_{\bar J}\Omega_{\rm CP}
    \, .
\end{equation}
The equations of motion for the auxiliary fields are given by
\begin{equation}
\label{eq:fi}
    F^I=-G^{I\bar J}
    \left(
        W_{\bar J}^*+\Omega_{\bar J}F_\phi
    \right) \, ,
\end{equation}
where $G^{I\bar J}$ denotes the inverse K\"ahler metric, $W_I\equiv\partial_I W_{\rm CP}$, and $\Omega_I\equiv\partial_I\Omega_{\rm CP}$. At the supersymmetric vacuum specified in Eq.~\eqref{eq:GlobleSUSYvac}, both $W_{\rm CP}$ and $W_I$ vanish. Eliminating the auxiliary fields then yields
\begin{equation}
    \mathcal L_{K,\mathrm{aux}}^{\mathrm{on\text{-}shell}}
    =
    \left(
        \Omega_{\rm CP}
        -\Omega_I G^{I\bar J}\Omega_{\bar J}
    \right)|F_\phi|^2 \, .
\end{equation}
The coefficient of $|F_\phi|^2$ is real by virtue of the reality of the K\"ahler potential and the Hermiticity of the K\"ahler metric, even in the presence of complex flavon VEVs. The K\"ahler potential evaluated at the supersymmetric vacuum therefore modifies the coefficient of $|F_\phi|^2$ but does not induce a CP-violating phase of $F_\phi$.

The absence of a CP-violating phase of $F_\phi$ can be understood more generally from the $R$ symmetry imposed on the visible brane. While the complex flavon VEVs spontaneously break CP, they preserve the $R$ symmetry. The compensator-induced VEVs of the driving fields $S_a$ are proportional to $F_\phi^*$, as shown in Eq.~\eqref{eq:dSa}, while the flavon auxiliary fields are estimated from Eq.~\eqref{eq:fi} as
\begin{equation}
    F^{Z_j}
    \sim
    F_\phi \Lambda_{\rm CP}\eta_j \, ,
    \label{eq:flavonFterm}
\end{equation}
where $\eta_j$ are dimensionless coefficients that depend on the complex flavon VEVs and are expected to be at most of order unity in the absence of additional hierarchies in the SCPV sector. The auxiliary fields of the driving fields are induced at order $|F_\phi|^2$. Furthermore, the compensator-induced VEV of $X$ is proportional to $F_\phi^*$, as discussed in Sec.~\ref{sec:susy_breaking}. Hence, the $R$-charged VEVs and auxiliary fields induced on the visible brane do not constitute independent sources of $R$-symmetry breaking. In the absence of explicit $R$-symmetry breaking transmitted from the hidden brane, $F_\phi$ is the only independent source of $R$-symmetry breaking in the visible-brane interactions. Solving the equations of motion for the visible-sector fields at fixed $F_\phi$ yields an effective potential for $F_\phi$. The $R$ invariance of the visible-brane interactions requires this potential to be invariant under $F_\phi \to e^{-2i\alpha}F_\phi$. It can hence depend on $F_\phi$ only through $|F_\phi|^2$, even in the presence of complex flavon VEVs. The visible-brane interactions can thus modify the magnitude of $F_\phi$ but do not generate an independent CP-violating phase.

The constant superpotential on the hidden brane, however, explicitly breaks the $R$ symmetry. We now examine how the transmission of SUSY breaking through bulk gravitational interactions can induce a CP-violating phase of $F_\phi$. First, consider corrections to the terms quadratic in the radion and compensator auxiliary fields. Including the gravitational Casimir contribution, the relevant auxiliary-field potential can be parametrized as
\begin{align}
    V_{\rm aux}
    =
    A|F_\phi|^2+B|F_T|^2
    +
    \left(
        CF_T^*F_\phi-3cM_5^3F_\phi
        +\text{h.c.}
    \right) \, ,
    \label{eq:generalAuxiliaryPotential}
\end{align}
where $A$ and $B$ are real, whereas $C$ can be complex in the presence of SCPV. In the absence of corrections from the visible-brane fields, these coefficients are given by
\begin{equation}
    A=2rM_5^3 \, , \qquad
    B=-\frac{1}{16\pi^2r^4} \, , \qquad
    C=M_5^3 \, .
\end{equation}
Eliminating $F_T$ from Eq.~\eqref{eq:generalAuxiliaryPotential}, we obtain
\begin{equation}
    V_{\rm aux}^{\rm eff}
    =
    \left(
        A-\frac{|C|^2}{B}
    \right)|F_\phi|^2
    -\left(
        3cM_5^3F_\phi+\text{h.c.}
    \right) \, .
\end{equation}
The resulting compensator $F$-term is given by
\begin{equation}
    F_\phi
    =
    \frac{3c^*M_5^3}
    {A-|C|^2/B} \, .
    \label{eq:FphiAlignment}
\end{equation}
Irrespective of the phase of $C$, the phase of $F_\phi$ remains aligned with that of $c^*$, up to a relative sign. Although $C$ can induce a CP-violating phase of $F_T$, the leading gravitational contribution to the gluino mass is proportional to $c^*|F_T|^2$ and hence insensitive to the phase of $F_T$. The complex radion-compensator mixing thus does not generate a correction to $\bar{\theta}$ through anomaly mediation.

Potentially nonvanishing contributions arise from corrections to the terms linear in the auxiliary fields or from higher-order auxiliary-field interactions. In particular, the auxiliary field of $X$, $F_X\sim -m^2$, provides a source of SUSY breaking independent of $F_\phi$. As an example of a higher-dimensional operator involving both the explicit $R$-symmetry breaking on the hidden brane and SCPV on the visible brane, consider
\begin{equation}
    \Delta\mathcal{L}
    =
    \int d^4\theta\,
    \phi^\dagger\phi
    \frac{C_{\rm mix}cm^2X^\dagger}
    {16\pi^2M_5^{\ell_X+1}(T+T^\dagger)^{\ell_X}}
    \frac{Z_1^p(Z_2^\dagger)^q}{M_5^{p+q}}
    +\text{h.c.} \, ,
    \label{eq:gravitationalMixedOperator}
\end{equation}
where $C_{\rm mix}$ denotes a real dimensionless coefficient and $pk_{Z_1}=qk_{Z_2}$ is required by the horizontal $U(1)_F$ symmetry. The factor $c$ compensates the $R$ charge of $X^\dagger$. The integer $\ell_X>0$ parametrizes the radion dependence of the operator, whose precise form depends on the gravitational interactions generating it. To make the compensator dependence explicit, we introduce the function,
\begin{equation}
    K_{\rm mix}
    \equiv
    \frac{C_{\rm mix}cm^2}
    {16\pi^2M_5^{\ell_X+1}(T+T^\dagger)^{\ell_X}}
    \frac{Z_1^p(Z_2^\dagger)^q}{M_5^{p+q}} \, .
\end{equation}
In terms of the canonically normalized superfield $\hat X=\phi X$, Eq.~\eqref{eq:gravitationalMixedOperator} becomes
\begin{equation}
    \Delta\mathcal{L}
    =
    \int d^4\theta\,
    \phi K_{\rm mix}\hat X^\dagger
    +\text{h.c.} \, .
\end{equation}
Among the component terms generated by this operator, the dominant contribution to the phase of $F_\phi$ arises from the mixing between the radion and SUSY-breaking auxiliary fields,
\begin{equation}
    \Delta\mathcal{L}_{\rm aux}
    \supset
    F_{\hat X}^*
    \frac{\partial K_{\rm mix}}{\partial T}F_T
    +\text{h.c.}
    =
    -\frac{\ell_X}{2r}K_{\rm mix}
    F_{\hat X}^*F_T+\text{h.c.} \, .
\end{equation}
The corresponding correction to the auxiliary-field potential can be written as
\begin{equation}
    \Delta V_{\rm aux}
    \supset
    M_5^3\left(F_T^*\delta M+\text{h.c.}\right) \, ,
\end{equation}
where $\delta M$ denotes a complex parameter of mass dimension one. Using the estimates of $m^2$ and $F_{\hat X}$ obtained in Sec.~\ref{sec:susy_breaking}, we find
\begin{equation}
    \delta M
    \sim
    -C_{\rm mix}
    \frac{\ell_X |c|^2 c^*\pi^{\ell_X+1}}{16}
    \left(\frac{M_5}{M_{\rm Pl}}\right)^{2\ell_X+10}
    M_5\lambda_1^p\lambda_2^q e^{iq\beta} \, .
    \label{eq:deltaM}
\end{equation}
Other component terms generated by the same operator give subleading contributions to the phase of $F_\phi$. In particular, the contribution involving $|F_T|^2\mathcal{X}^*$ is suppressed by $(M_5/M_{\rm Pl})^2$ relative to that from $\delta M$, while those involving the compensator or flavon auxiliary fields are suppressed by $(M_5/M_{\rm Pl})^6$. We thus focus on the contribution from $\delta M$.

Including the dominant correction, the relevant auxiliary-field potential takes the form,
\begin{equation}
    V_{\rm aux}
    =
    M_5^3
    \left[
        2r|F_\phi|^2
        +
        \left\{
            F_T^*(F_\phi+\delta M)
            -3cF_\phi+\text{h.c.}
        \right\}
    \right]
    -
    \frac{|F_T|^2}{16\pi^2r^4} \, .
\end{equation}
Solving the equations of motion for $F_\phi$ and $F_T$ yields
\begin{equation}
    F_\phi
    =
    \frac{3c^*-16\pi^2M_5^3r^4\delta M}
    {2r+16\pi^2M_5^3r^4}
    \simeq
    F_\phi^{(0)}-\delta M \, ,
    \label{eq:correctedFphi}
\end{equation}
where $F_\phi^{(0)}$ denotes the compensator $F$-term in the absence of CP-violating corrections. The last approximation holds for $M_5\ll M_{\rm Pl}$. The complex phase of $\delta M$ is therefore transmitted to the gluino mass through anomaly mediation,
\begin{equation}
    M_{\tilde g}^{\rm anomaly}
    =
    \frac{\beta_{g_3}}{g_3}F_\phi \, ,
\end{equation}
where $\beta_{g_3}$ denotes the beta function of the strong gauge coupling. The resulting correction to the strong CP phase is estimated as
\begin{equation}
    |\delta\bar{\theta}_{\rm anomaly}^{(XT)}|
    \lesssim
    3\left|\frac{\beta_{g_3}}{g_3}\right|
    \left|\frac{\delta M}{M_{\tilde g}}\right|
    \sim
    \frac{g_3^2}{16\pi^2}
    \frac{\ell_X\pi^{\ell_X-1}}{16}
    \left(\frac{M_5}{M_{\rm Pl}}\right)^{2\ell_X+2}
    \lambda_1^p\lambda_2^q \, ,
    \label{eq:thetaAnomalyXT}
\end{equation}
up to dimensionless coefficients. We can see that the contribution is highly suppressed by powers of $M_5/M_{\rm Pl}$ in addition to the suppression associated with the horizontal symmetry, and is negligible in the parameter region of interest even for $\ell_X=1$.

Another potentially relevant operator involves
the driving fields,
\begin{equation}
    \Delta\mathcal{L}_S
    =
    \int d^4\theta\,\phi^\dagger\phi
    \frac{C_Sc^*}
    {16\pi^2M_5^{\ell_S+1}(T+T^\dagger)^{\ell_S}}
    \sum_a S_a h_a(Z_j)
    +\text{h.c.} \, ,
    \label{eq:gravitationalDrivingOperator}
\end{equation}
where $C_S$ is a real dimensionless coefficient, $h_a$ are holomorphic functions of mass dimension two carrying the same $U(1)_F$ charges as $f_a$, and $\ell_S>0$ parametrizes the radion dependence. The operator generates additional tadpoles for the driving fields proportional to $c^*|F_T|^2$. The interference between these tadpoles and the compensator-induced tadpoles generates, after eliminating the driving fields, a term proportional to $c|F_T|^2F_\phi\sum_a g_a h_a^*/m_S^2$ with a potentially complex coefficient. Assuming that $h_a$ and $f_a$ consist of monomials of comparable magnitudes, we estimate $|g_a h_a^*|/m_S^2\lesssim\Lambda_{\rm CP}^2$. The corresponding contribution to the strong CP phase through anomaly mediation is estimated as
\begin{equation}
    |\delta\bar{\theta}_{\rm anomaly}^{(S)}|
    \lesssim
    \frac{g_3^2}{16\pi^2}
    \left(\frac{M_5}{M_{\rm Pl}}\right)^{2\ell_S+4}
    \left(\frac{\Lambda_{\rm CP}}{M_5}\right)^2 \, ,
    \label{eq:thetaAnomalyS}
\end{equation}
up to dimensionless coefficients. Although this contribution does not necessarily involve the same suppression from the horizontal symmetry as Eq.~\eqref{eq:thetaAnomalyXT}, it is sufficiently small in the parameter region of interest.

In conventional gravity-mediated SUSY-breaking models, the conformal compensator $F$-term is generally of the order of the gravitino mass, and its CP-violating phase can induce a sizable correction to the strong CP phase through anomaly mediation. In our framework, the no-scale structure suppresses the magnitude of $F_\phi$, while the $R$ symmetry on the visible brane and the extra-dimensional separation of sources of CP and explicit $R$-symmetry breaking suppress its CP-violating phase.

\subsection{Radiative corrections}
\label{subsec:radiative}

We now examine radiative corrections to the strong CP phase arising from soft SUSY-breaking terms. In particular, the complex flavor structure of the squark mass matrices and trilinear scalar couplings can induce CP-violating corrections to the quark and gluino masses as well as to the Higgs bilinear parameter $B_\mu$. The relevant soft SUSY-breaking terms are given by
\begin{align}
-{\cal L}_{\rm soft} \supset {}&
\tilde{Q}_i^\dagger
(m_{\tilde{Q}}^2)_{ij}\tilde{Q}_j
+\tilde{\bar{u}}_i
(m_{\tilde{\bar{u}}}^2)_{ij}
\tilde{\bar{u}}_j^\dagger
+\tilde{\bar{d}}_i
(m_{\tilde{\bar{d}}}^2)_{ij}
\tilde{\bar{d}}_j^\dagger
\nonumber\\
&+\biggl(
\frac{1}{2}M_{\tilde{g}}\tilde{g}\tilde{g}
-A^u_{ij}H_u\tilde{\bar{u}}_i\tilde{Q}_j
+A^d_{ij}H_d\tilde{\bar{d}}_i\tilde{Q}_j
-B_\mu H_u H_d
+{\rm h.c.}
\biggr)\,.
\end{align}
In our framework, CP violation originates solely from the complex flavon VEVs introduced in Sec.~\ref{subsec:conditions}, with no independent source of CP violation in the SUSY-breaking sector. The complex phases transmitted to the soft SUSY-breaking parameters can induce radiative corrections to the quark and gluino masses. The resulting correction to the strong CP phase is given by
\begin{align}
\label{eq:geneal_d_theta}
\delta\bar{\theta}_{\rm radiative}^{(m)}
=
{\rm Im}\,{\rm Tr}\left(
m_d^{-1}\delta m_d+m_u^{-1}\delta m_u
\right)
+3{\rm Im}\left(
\frac{\delta M_{\tilde{g}}}{M_{\tilde{g}}}
\right)\,,
\end{align}
where $\delta m_d$, $\delta m_u$ and $\delta M_{\tilde{g}}$ represent the radiative corrections to the down-type quark, up-type quark and gluino masses, respectively. The flavor-violating squark masses generated by the higher-dimensional operators in Sec.~\ref{subsec:high} can give rise to potentially large corrections to $\bar{\theta}$. In the following, we evaluate these contributions and examine their suppression by the large mass hierarchy between squarks and gauginos in our split SUSY framework.

\begin{figure}
    \centering

\begin{subfigure}[b]{0.42\textwidth}
    \centering
\begin{tikzpicture}[baseline=(current bounding box.center)]
\begin{feynman}

\coordinate (ll) at  (-3.00, 0);
\coordinate (rr)  at ( 3.00, 0);
\coordinate (ml) at  (-1.30, 0);
\coordinate (mr)  at ( 1.30, 0);

\draw (ml) to[out=90, in=90] (mr);
\draw[dashed] (ml) to[out=-90, in=-90] (mr);

\draw[fermion] (ll) -- (ml);
\draw[fermion] (rr) -- (mr);
\draw[gluon]   (ll) -- (ml);
\draw[gluon]   (rr) -- (mr);

\draw[line width=0.8pt] (-0.15,0.15+0.75) -- (0.15, -0.15+0.75);
\draw[line width=0.8pt] (-0.15,-0.15+0.75) -- (0.15,0.15+0.75);

\draw[line width=0.8pt] (-0.15,0.15-0.75) -- (0.15, -0.15-0.75);
\draw[line width=0.8pt] (-0.15,-0.15-0.75) -- (0.15,0.15-0.75);

\node[left=10pt]  at ($(ml)+(-0.3,0.5)$) {$\tilde g$};
\node[right=10pt] at ($(mr)+(0.3,0.5)$) {$\tilde g$};
\node at ($(0,1.15)$) {$m_{q}$};
\node at ($(0,-1.2)$) {$\tilde A^{q} v_q$};

\end{feynman}
\end{tikzpicture}
\caption{}
    \label{fig:gluino_LO}
\end{subfigure}
\hfill
\begin{subfigure}[b]{0.42\textwidth}
    \centering
\begin{tikzpicture}[baseline=(current bounding box.center)]
\begin{feynman}

\coordinate (ll) at  (-3.00, 0);
\coordinate (rr)  at ( 3.00, 0);
\coordinate (ml) at  (-1.30, 0);
\coordinate (mr)  at ( 1.30, 0);

\draw (ml) to[out=90, in=90] (mr);
\draw[dashed] (ml) to[out=-90, in=-90] (mr);

\draw[fermion] (ll) -- (ml);
\draw[fermion] (rr) -- (mr);
\draw[gluon]   (ll) -- (ml);
\draw[gluon]   (rr) -- (mr);

\draw[line width=0.8pt] (-0.15,0.15+0.75) -- (0.15, -0.15+0.75);
\draw[line width=0.8pt] (-0.15,-0.15+0.75) -- (0.15,0.15+0.75);

\draw[line width=0.8pt] (-0.15,0.15-0.75) -- (0.15, -0.15-0.75);
\draw[line width=0.8pt] (-0.15,-0.15-0.75) -- (0.15,0.15-0.75);

\draw[line width=0.8pt] (-0.15-1,0.15-0.5) -- (0.15-1, -0.15-0.5);
\draw[line width=0.8pt] (-0.15-1,-0.15-0.5) -- (0.15-1,0.15-0.5);

\draw[line width=0.8pt] (-0.15+1,0.15-0.5) -- (0.15+1, -0.15-0.5);
\draw[line width=0.8pt] (-0.15+1,-0.15-0.5) -- (0.15+1,0.15-0.5);

\draw[line width=0.8pt] (-0.15+1,0.15+0.5) -- (0.15+1, -0.15+0.5);
\draw[line width=0.8pt] (-0.15+1,-0.15+0.5) -- (0.15+1,0.15+0.5);

\draw[line width=0.8pt] (-0.15-1,0.15+0.5) -- (0.15-1, -0.15+0.5);
\draw[line width=0.8pt] (-0.15-1,-0.15+0.5) -- (0.15-1,0.15+0.5);

\node[left=10pt]  at ($(ml)+(-0.3,0.5)$) {$\tilde g$};
\node[right=10pt] at ($(mr)+(0.3,0.5)$) {$\tilde g$};
\node at ($(0,1.15)$) {$m_{q}$};
\node at ($(0,-1.2)$) {$\tilde A^{q}v_q$};
\node at ($(-1.2,0.95)$) {$m_{q}$};
\node at ($(+1.2,0.95)$) {$m_{q}$};

\node at ($(-1.2,-1)$) {$\delta m^2_{\tilde{\bar q}}$};
\node at ($(+1.2,-1)$) {$\delta m_{\tilde{Q}}^2$};

\end{feynman}
\end{tikzpicture}
\caption{}
    \label{fig:gluino_NLO}
\end{subfigure}
\caption{Radiative corrections to the gluino mass phase induced by the flavor-violating soft SUSY-breaking terms.
Here, $q=u,d$, and $\delta m_{\tilde{Q}}^2$ and
$\delta m_{\tilde{\bar{q}}}^2$ denote the off-diagonal
components of the left- and right-handed squark
mass-squared matrices, respectively.}
\label{fig:gluino}
\end{figure}
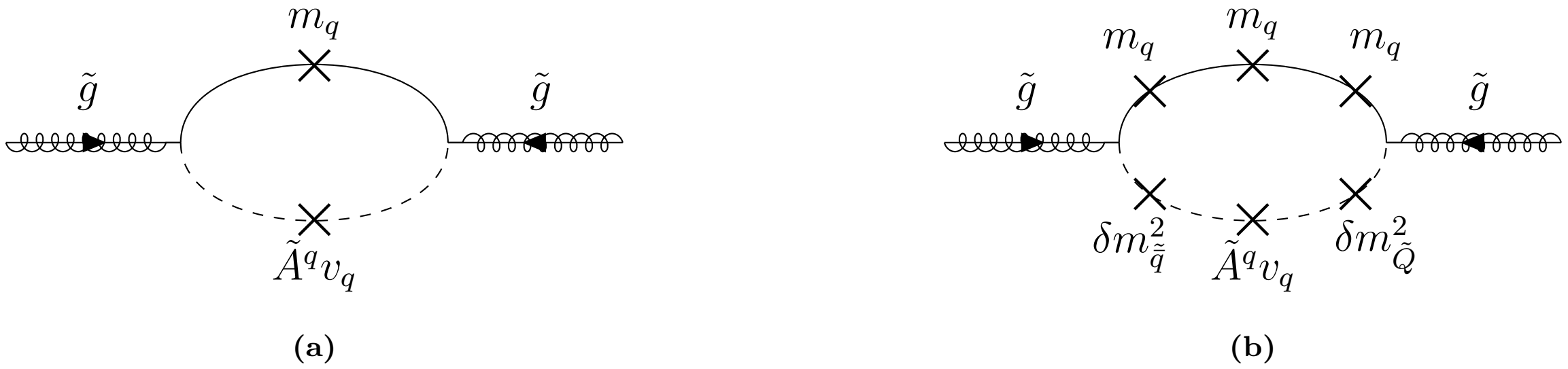

The leading radiative correction to the gluino mass is represented by the diagram in Fig.~\ref{fig:gluino_LO}. The effective trilinear couplings entering the left-right squark mixing are defined as $\tilde{A}^{d} \equiv A^{d}+y^{d}\mu^*v_u/v_d$ and $\tilde{A}^{u} \equiv A^{u}+y^{u}\mu^*v_d/v_u$. Here, $A^q$ includes all contributions to the soft trilinear couplings, including those induced by the flavon $F$-terms. The CP-violating part of the gluino mass correction vanishes if $\tilde{A}^{q}$ is proportional to $y^q$ with a real proportionality coefficient. Fig.~\ref{fig:gluino_NLO} illustrates additional contributions involving flavor-violating squark mass insertions. The corresponding contributions to the strong CP phase are estimated as\footnote{The Nelson-Barr mechanism~\cite{Nelson:1983zb,Barr:1984qx,Barr:1984fh}
provides an alternative realization of SCPV as a solution to the strong CP problem. In supersymmetric realizations of the Nelson-Barr mechanism, the diagrams in Fig.~\ref{fig:gluino} can give rise to dangerously large corrections to $\bar{\theta}$ in the absence of flavor universality in the squark sector, as discussed in Ref.~\cite{Evans:2020vil}.}
\begin{align}
    \delta\bar{\theta}_{\tilde{g}}^A
    &\simeq 3\,{\rm Im}\left(
    \frac{\delta M_{\tilde{g}}^A}{M_{\tilde{g}}}
    \right)
    \sim
    \frac{\alpha_s}{4\pi}
    \sum_{q=u,d}
    \frac{v_q^2}{m_{\rm soft}^2 M_{\tilde{g}}}
    {\rm Im}\,{\rm Tr}\left[
    (y^q)^\dagger\tilde{A}^q
    \right]\,,
    \label{eq:theta_g1}
\end{align}
and
\begin{align}
    \delta\bar{\theta}_{\tilde g}^{m}
    \sim
    \frac{\alpha_s}{4\pi}
    \sum_{q=u,d}
    \frac{v_q^4}{M_{\tilde g}m_{\rm soft}^8}
    {\rm Im}\,{\rm Tr}\left[
    (y^q)^\dagger y^q (y^q)^\dagger
    \delta m_{\tilde{\bar q}}^2
    \tilde A^q
    \delta m_{\tilde Q}^2
    \right]\,,
    \label{eq:theta_g2}
\end{align}
respectively, up to numerical factors. Here, $\alpha_s/(4\pi)=g_3^2/(16\pi^2)$ is the QCD loop factor, and $v_q$ ($q=u,d$) denote the Higgs VEVs. In the mass insertion approximation, we take $m_{\rm soft}^2$ to be the common diagonal squark mass-squared parameter, with the off-diagonal components $\delta m_{\tilde Q}^2$ and $\delta m_{\tilde{\bar q}}^2$ treated as perturbations.

\begin{figure}
    \centering

\begin{subfigure}[b]{0.42\textwidth}
    \centering
\begin{tikzpicture}[baseline=(current bounding box.center)]
\begin{feynman}

\coordinate (ll) at  (-3.00, 0);
\coordinate (rr)  at ( 3.00, 0);
\coordinate (ml) at  (-1.30, 0);
\coordinate (mr)  at ( 1.30, 0);

\draw [gluon] (ml) to[out=90, in=90] (mr);
\draw (ml) to[out=90, in=90] (mr);
\draw[dashed] (ml) to[out=-90, in=-90] (mr);

\draw[fermion] (ll) -- (ml);
\draw[fermion] (rr) -- (mr);

\draw[line width=0.8pt] (-0.15,0.15+0.75) -- (0.15, -0.15+0.75);
\draw[line width=0.8pt] (-0.15,-0.15+0.75) -- (0.15,0.15+0.75);

\draw[line width=0.8pt] (-0.15,0.15-0.75) -- (0.15, -0.15-0.75);
\draw[line width=0.8pt] (-0.15,-0.15-0.75) -- (0.15,0.15-0.75);

\node[left=10pt]  at ($(ml)+(-0.3,0.5)$) {$q_R$};
\node[right=10pt] at ($(mr)+(0.3,0.5)$) {$q_L$};
\node at ($(0,1.15)$) {$M_{\tilde g}$};
\node at ($(0,-1.2)$) {$\tilde A^{q}v_q$};

\end{feynman}
\end{tikzpicture}
\caption{}
    \label{fig:quark_LO}
\end{subfigure}
\hfill
\begin{subfigure}[b]{0.42\textwidth}
    \centering
\begin{tikzpicture}[baseline=(current bounding box.center)]
\begin{feynman}

\coordinate (ll) at  (-3.00, 0);
\coordinate (rr)  at ( 3.00, 0);
\coordinate (ml) at  (-1.30, 0);
\coordinate (mr)  at ( 1.30, 0);

\draw [gluon] (ml) to[out=90, in=90] (mr);
\draw (ml) to[out=90, in=90] (mr);
\draw[dashed] (ml) to[out=-90, in=-90] (mr);

\draw[fermion] (ll) -- (ml);
\draw[fermion] (rr) -- (mr);

\draw[line width=0.8pt] (-0.15,0.15+0.75) -- (0.15, -0.15+0.75);
\draw[line width=0.8pt] (-0.15,-0.15+0.75) -- (0.15,0.15+0.75);

\draw[line width=0.8pt] (-0.15,0.15-0.75) -- (0.15, -0.15-0.75);
\draw[line width=0.8pt] (-0.15,-0.15-0.75) -- (0.15,0.15-0.75);

\draw[line width=0.8pt] (-0.15-1,0.15-0.5) -- (0.15-1, -0.15-0.5);
\draw[line width=0.8pt] (-0.15-1,-0.15-0.5) -- (0.15-1,0.15-0.5);

\draw[line width=0.8pt] (-0.15+1,0.15-0.5) -- (0.15+1, -0.15-0.5);
\draw[line width=0.8pt] (-0.15+1,-0.15-0.5) -- (0.15+1,0.15-0.5);

\node[left=10pt]  at ($(ml)+(-0.3,0.5)$) {$q_R$};
\node[right=10pt] at ($(mr)+(0.3,0.5)$) {$q_L$};
\node at ($(0,1.15)$) {$M_{\tilde g}$};
\node at ($(0,-1.2)$) {$\tilde A^{q}v_q$};
\node at ($(-1.2,-1)$) {$\delta m^2_{\tilde{\bar q}}$};
\node at ($(+1.2,-1)$) {$\delta m_{\tilde{Q}}^2$};

\end{feynman}
\end{tikzpicture}
\caption{}
    \label{fig:quark_NLO}
\end{subfigure}
\caption{Radiative corrections to the quark mass phases induced by the flavor-violating soft SUSY-breaking terms. Here, $q=u,d$, and $\delta m_{\tilde{Q}}^2$ and $\delta m_{\tilde{\bar{q}}}^2$ denote the off-diagonal components of the left- and right-handed squark mass-squared matrices, respectively.}
\label{fig:quark}
\end{figure}
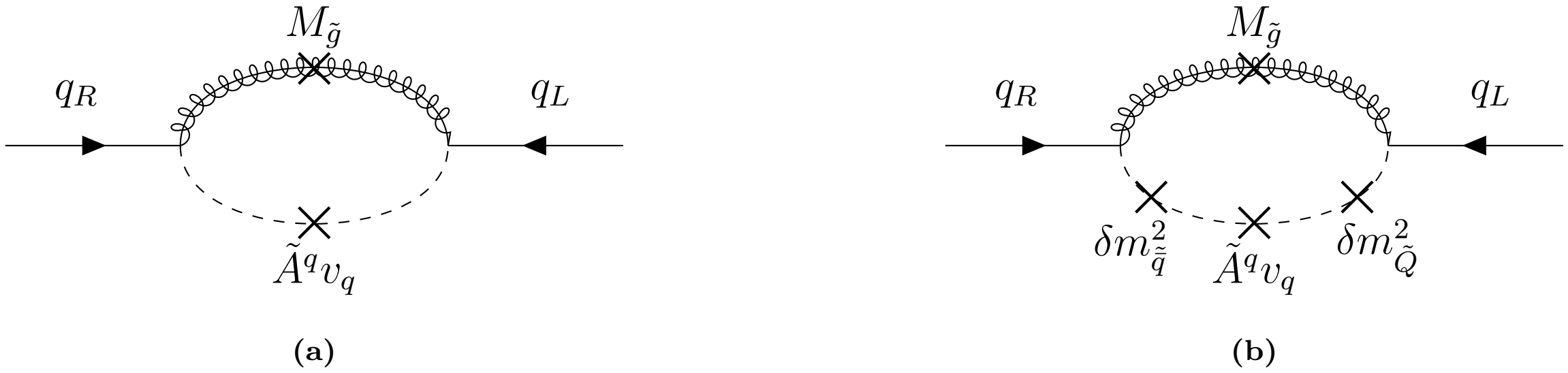

Similarly, the leading radiative correction to the quark mass matrix is represented by the diagram in Fig.~\ref{fig:quark_LO}. Additional contributions involving flavor-violating squark mass insertions are illustrated in Fig.~\ref{fig:quark_NLO}. The corresponding contributions to the strong CP phase are estimated as
\begin{align}
    \delta\bar{\theta}_q^A
    &\simeq
    {\rm Im}\,{\rm Tr}\left[
    m_q^{-1}\delta m_q^A
    \right]
    \sim
    \frac{\alpha_s}{4\pi}
    \frac{M_{\tilde g}}{m_{\rm soft}^2}
    {\rm Im}\,{\rm Tr}\left[
    (y^q)^{-1}\tilde A^q
    \right]\,,
    \label{eq:theta_q1}
\end{align}
and
\begin{align}
    \delta\bar{\theta}_q^m
    \sim
    \frac{\alpha_s}{4\pi}
    \frac{M_{\tilde g}}{m_{\rm soft}^6}
    {\rm Im}\,{\rm Tr}\left[
    (y^q)^{-1}
    \delta m_{\tilde{\bar q}}^2
    \tilde A^q
    \delta m_{\tilde Q}^2
    \right]\,,
    \label{eq:theta_q2}
\end{align}
respectively, for $q=u,d$, up to numerical factors.

We now evaluate the radiative corrections in the split SUSY framework developed in Sec.~\ref{sec:split}. The contribution to the trilinear couplings estimated in Eq.~\eqref{eq:Aterm} is highly suppressed, while the leading contribution generated via RG evolution from the gaugino masses is of the form $A^q_{\rm RG}\sim M_{\tilde g}y^q/(16\pi^2)$. The latter contribution is aligned with the Yukawa matrices and does not generate CP-violating corrections through Eqs.~\eqref{eq:theta_g1} and \eqref{eq:theta_q1} at leading order. The flavon $F$-terms discussed in the previous subsection generate additional trilinear couplings of the form,
\begin{equation}
    A_Z^q = \sum_a F^{Z_a}
    \frac{\partial y^q}{\partial Z_a}\,.
\end{equation}
Although these contributions are not necessarily aligned
with the Yukawa matrices, the flavon independence of
$\det y^q$ implies
\begin{equation}
    {\rm Tr}\left[(y^q)^{-1}A_Z^q\right]
    =
    \sum_a F^{Z_a}
    \frac{\partial}{\partial Z_a}\ln\det y^q
    =0\,.
\end{equation}
The corresponding contribution to
Eq.~\eqref{eq:theta_q1} therefore vanishes.
The correction to the gluino mass phase in
Eq.~\eqref{eq:theta_g1}, on the other hand, is suppressed
by the small ratio $v_q^2/m_{\rm soft}^2$.

Potentially enhanced radiative corrections arise from the flavor-violating squark mass insertions in the quark self-energy diagrams, owing to the inverse Yukawa matrices appearing in Eq.~\eqref{eq:theta_q2}. To illustrate the importance of the split SUSY spectrum, let us consider the down-type quark sector in the first charge assignment. Focusing on the contribution from the $\mu$ term to the left-right squark mixing, we take $\tilde A^d \simeq y^d\mu^*\tan\beta_H$, where $\tan\beta_H \equiv v_u/v_d$. The relevant components of the down-type Yukawa matrix and its inverse are
\begin{equation}
    (y^d)_{23}
    =a_{23}^d\frac{Z_1^2}{M_5^2}\,,
    \qquad
    \bigl[(y^d)^{-1}\bigr]_{11}
    \sim 5\times10^4\,,
\end{equation}
where the flavon fields are evaluated at their VEVs. Taking the dimensionless coefficients of the higher-dimensional operators generating off-diagonal squark masses to be comparable to those of the leading operators generating the diagonal masses, we obtain
\begin{equation}
    (\delta m_{\tilde{\bar d}}^2)_{12}
    \sim \frac{Z_1^3}{M_5^3}m_{\rm soft}^2\,,
    \qquad
    (\delta m_{\tilde Q}^2)_{31}
    \sim \left[
    \frac{(Z_2^\dagger)^3}{M_5^3}
    +\frac{(Z_1^\dagger)^5}{M_5^5}
    \right]m_{\rm soft}^2\,,
\end{equation}
up to real dimensionless coefficients. The term proportional to $(Z_1^\dagger)^5$ does not contribute to the imaginary part of the product considered below, since $Z_1$ has a real VEV. One of the contributions to Eq.~\eqref{eq:theta_q2} is then estimated as
\begin{align}
    \delta\bar\theta_d^m
    &\sim
    \frac{\alpha_s}{4\pi}
    \frac{M_{\tilde g}|\mu|\tan\beta_H}
    {m_{\rm soft}^6}
    {\rm Im}\left[
    \bigl[(y^d)^{-1}\bigr]_{11}
    (\delta m_{\tilde{\bar d}}^2)_{12}
    (y^d)_{23}
    (\delta m_{\tilde Q}^2)_{31}
    \right]
    \nonumber\\[1ex]
    &\sim
    \frac{\alpha_s}{4\pi}
    \frac{M_{\tilde g}|\mu|\tan\beta_H}
    {m_{\rm soft}^2}
    a_{23}^d\lambda_1^5\lambda_2^3
    \sin(3\beta)\times(5\times10^4)\,,
    \label{eq:theta_m_d}
\end{align}
where we have used the flavon VEVs $\langle Z_1\rangle=\lambda_1 M_5$ and $\langle Z_2\rangle=\lambda_2 M_5 e^{i\beta}$. For a non-split SUSY spectrum with $M_{\tilde g}\sim|\mu|\sim m_{\rm soft}$, the suppression from $\lambda_1^5\lambda_2^3\sim10^{-11}$ and the loop factor $\alpha_s/(4\pi)\sim10^{-2}$ can be compensated by the enhancement from the inverse Yukawa matrix. Taking $a_{23}^d$ and $\sin(3\beta)$ to be of order unity, the resulting correction can exceed the experimental upper bound on $|\bar\theta|$ by approximately two orders of magnitude, even for $\tan\beta_H\sim1$. In our split SUSY framework, the additional suppression factor $M_{\tilde g}|\mu|/m_{\rm soft}^2$ substantially reduces the radiative correction. The hierarchy between the scalar and fermionic superpartner masses thus plays an important role in maintaining the solution to the strong CP problem.

\begin{figure}
    \centering

\begin{tikzpicture}[baseline=(current bounding box.center)]
\begin{feynman}

\coordinate (ll) at  (-3.00, 0);
\coordinate (rr)  at ( 3.00, 0);
\coordinate (ml) at  (-1.30, 0);
\coordinate (mr)  at ( 1.30, 0);

\draw[dashed] (ml) to[out=90, in=90] (mr);
\draw[dashed] (ml) to[out=-90, in=-90] (mr);

\draw[dashed] (ll) -- (ml);
\draw[dashed] (rr) -- (mr);

\draw[line width=0.8pt] (-0.15,0.15+0.75) -- (0.15, -0.15+0.75);
\draw[line width=0.8pt] (-0.15,-0.15+0.75) -- (0.15,0.15+0.75);

\draw[line width=0.8pt] (-0.15,0.15-0.75) -- (0.15, -0.15-0.75);
\draw[line width=0.8pt] (-0.15,-0.15-0.75) -- (0.15,0.15-0.75);

\node[left=10pt]  at ($(ml)+(-0.3,0.5)$) {$H_u$};
\node[right=10pt] at ($(mr)+(0.3,0.5)$) {$H_d$};
\node at ($(0,1.2)$) {$\delta m_{\tilde{Q}}^2$};
\node at ($(0,-1.2)$) {$ \delta m_{\tilde{u}}^2$};
\node at ($(-1.6,-0.32)$) {$A^u$};
\node at ($(1.9,-0.32)$) {$\mu (y^u)^\dagger$};

\end{feynman}
\end{tikzpicture}
\caption{Leading radiative correction to the phase of $B_\mu$.}
\label{fig:B-term_radiative}
\end{figure}
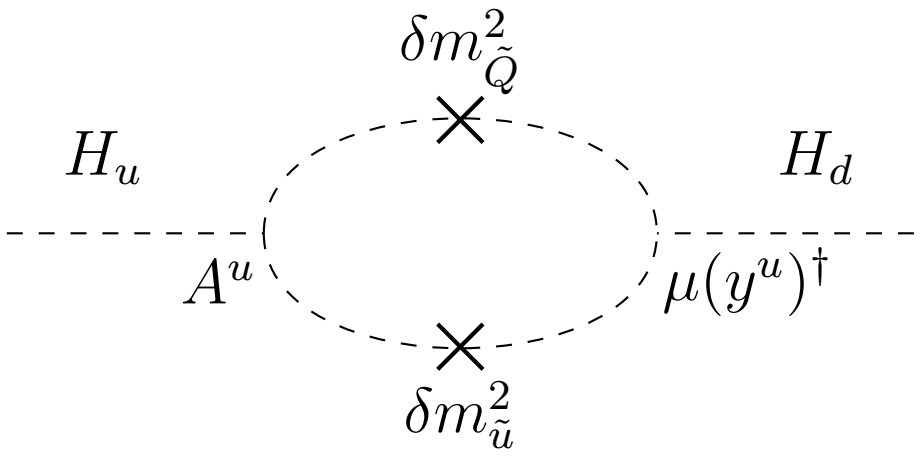

Another source of radiative corrections to the strong CP phase is the Higgs bilinear parameter $B_\mu$, whose phase enters $\bar\theta$ through the MSSM Higgs VEVs, as discussed in Sec.~\ref{subsec:high}. Radiative corrections to $B_\mu$ arise from the trilinear scalar couplings and the $\mu$ term, with representative diagrams involving flavor-violating squark mass insertions shown in Fig.~\ref{fig:B-term_radiative}. The contributions with zero and one squark mass insertion are estimated as
\begin{align}
    \delta B_\mu
    \sim \frac{\mu}{16\pi^2}
    \sum_{q=u,d}
    \Bigg\{
    L_q\,{\rm Tr}\left[A^q(y^q)^\dagger\right]
    +\frac{1}{m_{\rm soft}^2}
    {\rm Tr}\left[
    A^q\delta m_{\tilde Q}^2(y^q)^\dagger
    +A^q(y^q)^\dagger\delta m_{\tilde{\bar q}}^2
    \right]
    \Bigg\}\,,
    \label{eq:Bmu_radiative}
\end{align}
up to numerical factors, where $L_q$ denotes a real dimensionless loop function that can contain a logarithmic dependence on the renormalization scale. When $A^q$ is proportional to $y^q$ with a real proportionality coefficient, all the traces in Eq.~\eqref{eq:Bmu_radiative} are real, owing to the Hermiticity of the squark mass-squared matrices. The leading trilinear couplings generated through RG evolution from the gaugino masses hence do not induce a phase of $B_\mu$ at this order. Nonvanishing contributions can arise from trilinear couplings that are not aligned with the Yukawa matrices, including those induced by the flavon $F$-terms.

Since $B_\mu$ and $\mu$ are neutral under $U(1)_F$, the radiative correction to $B_\mu$ must be invariant under the horizontal symmetry. For contributions analytic in the flavon VEVs, the leading CP-violating combination is given by $Z_1^m(Z_2^\dagger)^n/M_5^{m+n}$ or its Hermitian conjugate, where $m$ and $n$ satisfy Eq.~\eqref{mncondition}. The corresponding contribution to the strong CP phase is estimated as
\begin{align}
    \left|\delta\bar\theta_{\rm radiative}^{(B)}\right|
    \simeq
    3\left|
    \frac{{\rm Im}\,\delta B_\mu}{B_\mu}
    \right|
    \sim
    \frac{1}{16\pi^2}
    \frac{|\mu|A_{\rm eff}}{m_{\rm soft}^2}
    \lambda_1^m\lambda_2^n\,,
    \label{eq:theta_B_radiative}
\end{align}
up to dimensionless coefficients and logarithmic factors, where $A_{\rm eff}$ denotes the characteristic mass scale of the non-aligned trilinear couplings and $B_\mu\sim m_{\rm soft}^2$ has been used. In the first charge assignment, the flavon suppression factor is given by $\lambda_1^5\lambda_2^3$. Unlike the radiative corrections to the quark mass phases, the correction to the phase of $B_\mu$ does not involve inverse Yukawa matrices and hence does not receive an enhancement from the small Yukawa couplings. The further suppression by $|\mu|A_{\rm eff}/m_{\rm soft}^2$ makes this contribution particularly small in the split SUSY framework.

\section{Results}
\label{sec:results}

\begin{figure}
    \centering
    \includegraphics[width=0.5\linewidth]{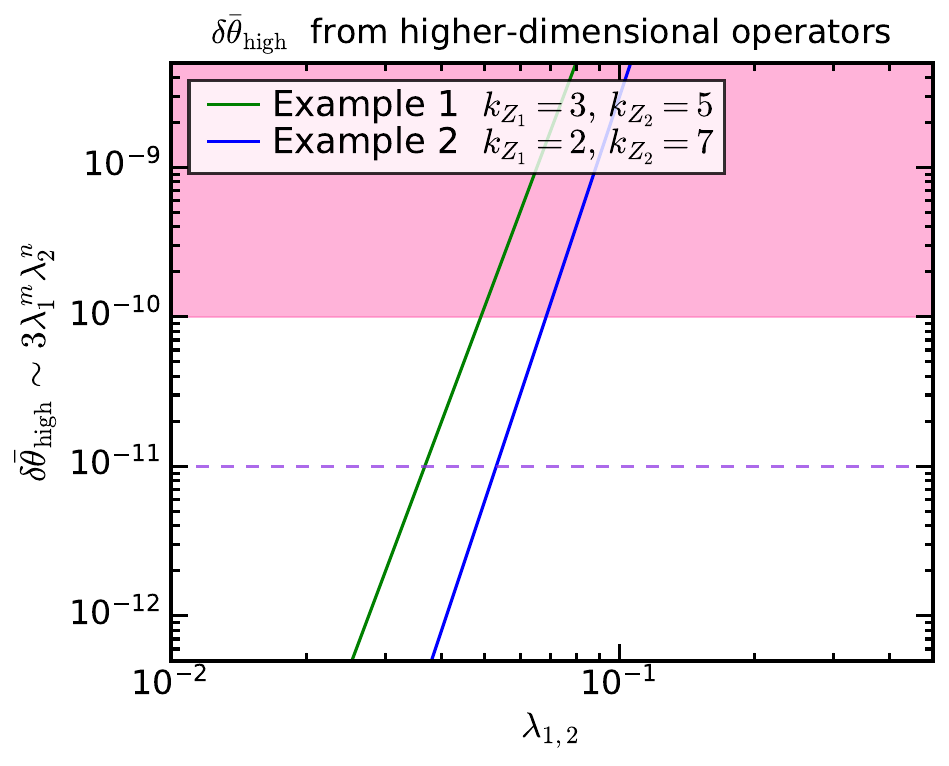}
    \caption{
    Contribution to the strong CP phase from the higher-dimensional operators as a function of the flavon VEV parameters, assuming $\lambda_1=\lambda_2$. The pink shaded region is excluded by the current experimental bound $|\bar\theta|\lesssim10^{-10}$, while the purple dashed line indicates $|\bar\theta|=10^{-11}$.
    }
    \label{fig:theta_high}
\end{figure}

Having examined the various sources of corrections to the strong CP phase, let us now present the resulting constraints on the model parameters and discuss the phenomenological implications of our split SUSY framework.

Figure~\ref{fig:theta_high} shows the contribution to $\bar\theta$ from higher-dimensional operators, estimated in Eq.~\eqref{eq:theta_high}, as a function of the flavon VEV parameters $\lambda_{1,2}$. For illustration, we take $\lambda_1=\lambda_2$. The green and blue lines correspond to the two charge assignments introduced in Sec.~\ref{sec:yukawa_pattern}, with $(k_{Z_1},k_{Z_2})=(3,5)$ and $(2,7)$, respectively. The pink shaded region is excluded by the current experimental bound $|\bar\theta|\lesssim10^{-10}$, which requires $\lambda_{1,2}\lesssim0.049$ for Example~1 and $\lambda_{1,2}\lesssim0.069$ for Example~2. Future neutron EDM experiments are expected to probe the strong CP phase down to $|\bar\theta|\sim10^{-11}$--$10^{-12}$ (see e.g. Ref.~\cite{Fujikura:2022sot} and references therein). The projected sensitivity of $|\bar\theta|\sim10^{-11}$, indicated by the purple dashed line, would extend the experimental reach to $\lambda_{1,2}\simeq0.037$ and $\lambda_{1,2}\simeq0.053$ for the two examples, respectively. Since these values of the flavon VEVs are compatible with realistic quark Yukawa matrices, future neutron EDM measurements offer a promising avenue for testing our framework, even if the scalar superpartners are far beyond the reach of collider experiments.

\begin{figure}
    \centering
    \includegraphics[width=0.495\linewidth]{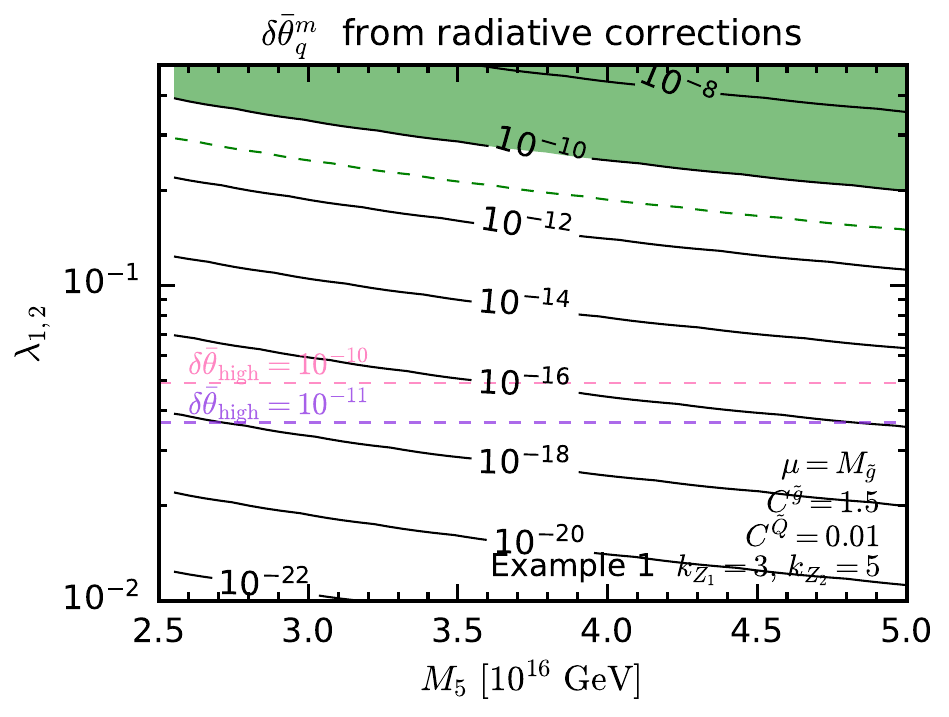}
    \includegraphics[width=0.495\linewidth]{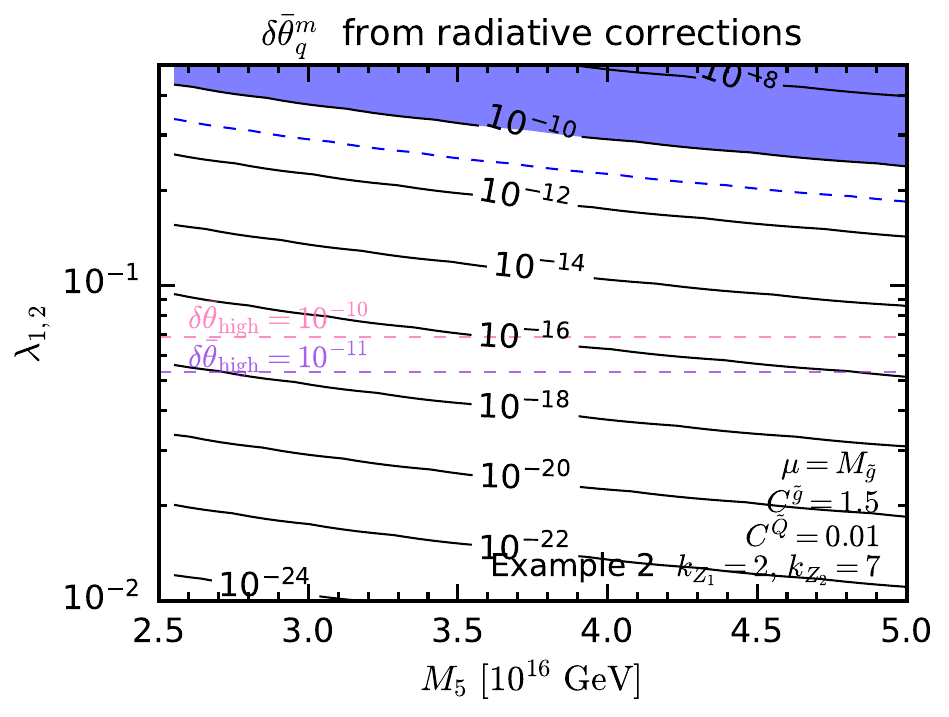}
    \caption{
    Radiative corrections to the strong CP phase from flavor-violating squark masses for Example~1 (left panel) and Example~2 (right panel), assuming $\lambda_1=\lambda_2$. The solid lines show contours of $|\delta\bar{\theta}_q^m|$ in the $(M_5,\lambda_{1,2})$ plane. The shaded regions are excluded by the requirement $|\delta\bar{\theta}_q^m|\lesssim10^{-10}$, while the green and blue dashed curves indicate $|\delta\bar{\theta}_q^m|=10^{-11}$. The horizontal pink and purple dashed lines represent the upper bounds on $\lambda_{1,2}$ from higher-dimensional operators for $|\delta\bar{\theta}_{\rm high}|\lesssim10^{-10}$ and $10^{-11}$, respectively.
    }
    \label{fig:theta_radiative}
\end{figure}

Figure~\ref{fig:theta_radiative} presents the contributions to $\bar\theta$ from radiative corrections involving flavor-violating squark masses, $\delta\bar\theta_q^m$, for Example~1 (left panel) and Example~2 (right panel). The solid lines show contours of $|\delta\bar\theta_q^m|$ in the $(M_5,\lambda_{1,2})$ plane, where we take $\lambda_1=\lambda_2$, $|\mu|=M_{\tilde g}$, $C^{\tilde Q}=0.01$, and $C^{\tilde g}=1.5$. The shaded regions are excluded by the requirement $|\delta\bar\theta_q^m|\lesssim10^{-10}$, while the green and blue dashed curves indicate $|\delta\bar\theta_q^m|=10^{-11}$ for the respective charge assignments. The horizontal pink and purple dashed lines represent the upper bounds on $\lambda_{1,2}$ obtained from the higher-dimensional operators for $|\delta\bar\theta_{\rm high}|\lesssim10^{-10}$ and $10^{-11}$, respectively. As discussed in Sec.~\ref{subsec:radiative}, the radiative corrections to the quark mass phases can receive a sizable enhancement from the inverse Yukawa matrices. In the absence of a large hierarchy between the scalar and fermionic superpartners, these corrections could impose more stringent constraints on the flavon VEVs than those arising from higher-dimensional operators. In our framework, however, the factor $M_{\tilde g}|\mu|/m_{\rm soft}^2$ provides an additional suppression of typically $\mathcal{O}(10^{-8})$. Consequently, throughout the parameter region satisfying the constraints from higher-dimensional operators, the radiative contributions shown in Fig.~\ref{fig:theta_radiative} remain well below the experimental upper bound on $|\bar\theta|$.

\begin{figure}
    \centering
    \includegraphics[width=0.8\linewidth]{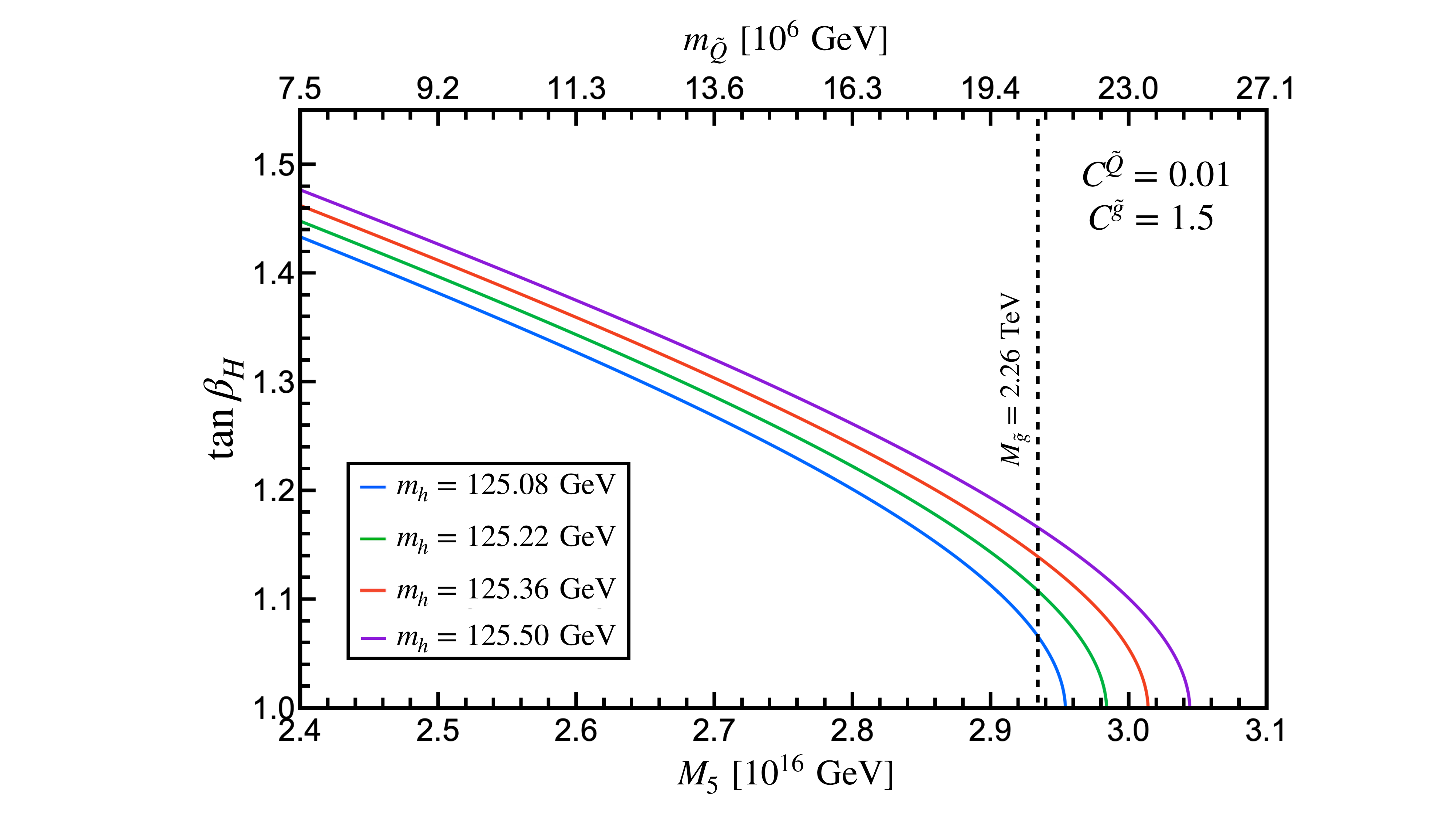}
    \caption{Contours of the Higgs boson mass in the $(M_5,\tan\beta_H)$ plane for $C^{\tilde Q}=0.01$ and $C^{\tilde g}=1.5$. The upper horizontal axis shows the corresponding squark mass scale $m_{\tilde Q}$. The vertical dotted line indicates the experimental lower bound on the gluino mass, $M_{\tilde g}>2.26~\mathrm{TeV}$, with the region to its left excluded.}
    \label{fig:h}
\end{figure}

Although the mass hierarchy characteristic of mini-split SUSY may already be sufficient to suppress radiative corrections involving flavor-violating squark masses, anomaly mediation poses an additional challenge to the solution to the strong CP problem. In conventional gravity mediation, the conformal compensator $F$-term is generally of the order of the gravitino mass, $|F_\phi|\sim m_{3/2}$. A CP-violating phase of $F_\phi$ can then be transmitted to the gluino mass through anomaly mediation, a contribution that cannot be suppressed by increasing the squark masses. The 5D no-scale supergravity model with Scherk-Schwarz SUSY breaking provides a unified framework in which a split SUSY spectrum naturally emerges while the conformal compensator $F$-term remains parametrically suppressed relative to the gravitino mass. The two potentially dangerous sources of corrections to the strong CP phase are therefore simultaneously suppressed by the underlying structure of the model.

An important phenomenological requirement for the present split SUSY framework is to reproduce the observed Higgs boson mass. Following the procedure described in Ref.~\cite{Giudice:2011cg}, we calculate the Higgs boson mass by matching the Higgs quartic coupling at the scalar superpartner mass scale and evolving it down to the electroweak scale using the RG equations. Figure~\ref{fig:h} shows the resulting Higgs boson mass in the $(M_5,\tan\beta_H)$ plane for $C^{\tilde Q}=0.01$ and $C^{\tilde g}=1.5$. The vertical dashed line indicates the experimental lower bound on the gluino mass, $M_{\tilde g}>2.26~\mathrm{TeV}$, which requires $M_5\gtrsim2.93\times10^{16}~\mathrm{GeV}$. For a given Higgs boson mass, a larger value of $M_5$, and hence a higher scalar superpartner mass scale, requires a smaller value of $\tan\beta_H$. The measured Higgs boson mass therefore places an upper bound on $M_5$ for $\tan\beta_H\geq1$. Combining the Higgs boson mass measurement with the gluino mass bound restricts the parameter space to a narrow region with $M_5\simeq(2.93-3.04)\times10^{16}~\mathrm{GeV}$
and 
$1\lesssim\tan\beta_H\lesssim1.17$, corresponding to a squark mass scale of $m_{\tilde Q}\sim2\times10^7~\mathrm{GeV}$.\footnote{A similar spectrum, with TeV-scale gauginos and sfermions around $10^7\,\mathrm{GeV}$, has been found in sequestered string models~\cite{Cicoli:2023gbd}.} It is remarkable that the split SUSY spectrum responsible for suppressing radiative corrections to the strong CP phase is compatible with the observed Higgs boson mass for a five-dimensional Planck scale close to the GUT scale.

\begin{figure}
    \centering
    \includegraphics[width=0.5\linewidth]{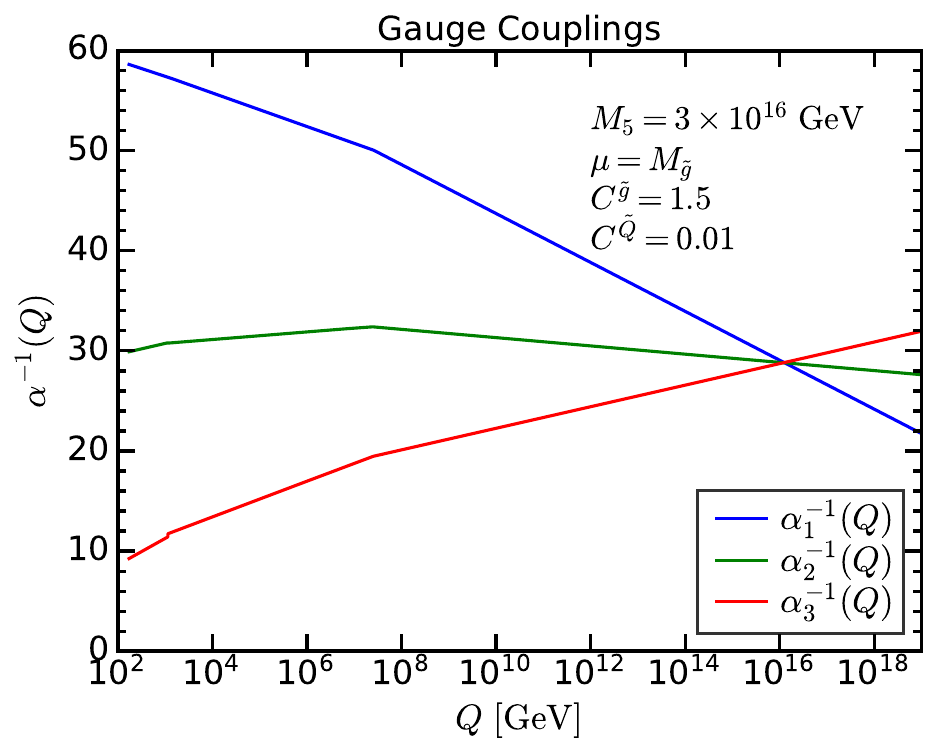}
    \caption{RG evolution of the inverse gauge couplings for $M_5=3\times10^{16}~\mathrm{GeV}$, $\mu=M_{\tilde g}$, $C^{\tilde g}=1.5$ and $C^{\tilde Q}=0.01$. The three gauge couplings approximately unify at $M_{\rm GUT}\simeq1.3\times10^{16}~\mathrm{GeV}$.
    }
    \label{fig:gauge_coupling}
\end{figure}

Another attractive feature of split SUSY is that it preserves gauge coupling unification despite the large mass hierarchy between the scalar and fermionic superpartners. Figure~\ref{fig:gauge_coupling} shows the RG evolution of the inverse gauge couplings for $M_5=3\times10^{16}~\mathrm{GeV}$, $\mu=M_{\tilde g}$, $C^{\tilde g}=1.5$ and $C^{\tilde Q}=0.01$. The three gauge couplings approximately unify at $M_{\rm GUT}\simeq1.3\times10^{16}~\mathrm{GeV}$, suggesting the possibility of embedding our framework into a SUSY GUT, such as an $SU(5)$ GUT. An important implication of the split SUSY spectrum for SUSY GUTs is the suppression of proton decay induced by dimension-five operators arising from color-triplet Higgs exchange. The dressing loop functions are suppressed by $M_{\tilde g}/m_{\rm soft}^2$ or $\mu/m_{\rm soft}^2$, leading to a substantial suppression of the corresponding proton decay rates. Proton decay is then expected to be dominated by dimension-six operators arising from the exchange of heavy GUT gauge bosons. Following the calculations in Refs.~\cite{Goto:1998qg,Nagata:2013sba,Nagata:2013ive,Ellis:2015rya,Ellis:2019fwf,Alonso:2014zka,Nihei:1994tx,Yoo:2021gql,Hamaguchi:2022yjo},
we estimate the proton lifetime as
\begin{equation}
    \tau(p\to\pi^0 e^+)
    \simeq 6.4\times10^{35}
    \left(
        \frac{M_X}{1.3\times10^{16}~\mathrm{GeV}}
    \right)^4
    ~\mathrm{years}\,,
\end{equation}
where $M_X$ denotes the GUT gauge boson mass. For $M_X\simeq M_{\rm GUT}$, the estimated proton lifetime is well above the current lower bound from Super-Kamiokande, $\tau(p\to\pi^0 e^+)>2.4\times10^{34}~\mathrm{years}$~\cite{Super-Kamiokande:2020wjk}, and exceeds the projected sensitivity of Hyper-Kamiokande, $7.8\times10^{34}~\mathrm{years}$~\cite{Hyper-Kamiokande:2018ofw}. The heavy scalar superpartners that play a crucial role in suppressing radiative corrections to the strong CP phase therefore provide an additional advantage in suppressing proton decay in SUSY GUTs.

\section{Conclusion}
\label{sec:conclu}

In this paper, we have presented a supersymmetric framework to solve the strong CP problem via SCPV.
A $U(1)$ horizontal symmetry, together with the holomorphic structure of the superpotential, ensures that the determinants of the quark Yukawa matrices are independent of the complex flavon VEVs. Then, the strong CP phase vanishes at tree level, while the relative phase between the two flavon VEVs generates a nonzero CKM phase. The radiative stability of the strong CP phase is an essential aspect of the supersymmetric realization of SCPV. In the present framework, SCPV is implemented in split SUSY based on five-dimensional no-scale supergravity with Scherk-Schwarz SUSY breaking. The underlying structure of the model naturally generates a large mass hierarchy between scalar superpartners and gauginos and higgsinos, while keeping the conformal compensator $F$-term parametrically smaller than the gravitino mass. The former suppresses radiative corrections involving flavor-violating squark masses, whereas the latter suppresses potentially dangerous contributions from anomaly mediation. We have further examined higher-dimensional operators involving the flavon fields, which can introduce complex phases into the gluino mass and the Higgs bilinear parameter. For the two horizontal charge assignments considered in this paper, the resulting constraints on the flavon VEVs are compatible with realistic quark Yukawa matrices. The strong CP phase can therefore remain below the current
experimental bound without relying on cancellations among
the different contributions, while being potentially within
the reach of future neutron EDM experiments.
The improved sensitivity of these experiments offers a
promising opportunity to probe the CP-violating sector
even if the scalar superpartners are far beyond the reach
of collider experiments.

The resulting split SUSY spectrum is consistent with the observed Higgs boson mass and current experimental bounds on the gaugino masses. For our choice of parameters, the Higgs boson mass measurement and the gluino mass bound favor a five-dimensional Planck scale around $3\times10^{16}~\mathrm{GeV}$ and $\tan\beta_H$ close to unity. Gauge coupling unification is maintained at a scale of approximately $1.3\times10^{16}~\mathrm{GeV}$, suggesting the possibility of embedding the framework into a SUSY GUT. In this context, the heavy scalar superpartners responsible for suppressing radiative corrections to the strong CP phase provide the additional benefit of suppressing proton decay.

Several directions remain to be explored. While our focus in this paper has been on the strong CP problem, it would be interesting to investigate whether the horizontal symmetry can simultaneously account for the observed hierarchies of quark and lepton masses and mixing angles. The cosmological implications of the present framework, including the origin of the baryon asymmetry in the presence of SCPV and the production of neutralino dark matter, deserve further investigation.

\section*{Acknowledgments}

We would like to thank Yoshihiro Shigekami and Zhihao Zhang for helpful discussions. Y.N. is supported by Natural Science Foundation of Shanghai. H.O. was supported by JSPS KAKENHI Grant Numbers JP25H01539 and JP26K07087.

\appendix

\section{An explicit realization of SCPV}
\label{app:SCPV}

In this appendix, we present an explicit realization of the CP-violating supersymmetric vacuum assumed in our framework. Let us consider the first example of the horizontal charge assignments in Sec.~\ref{example1}, with $k_{Z_1}=3$ and $k_{Z_2}=5$. In addition to the two flavon superfields $Z_1$ and $Z_2$, we introduce an SM-singlet chiral superfield $S$ with horizontal charge $k_S=-30$ and $R$-charge $2$. The flavon superfields carry vanishing $R$-charges. The leading superpotential consistent with these charge assignments is given by
\begin{equation}
    W_{\rm CP}
    =S\left(
        a\frac{Z_1^{10}}{M_5^8}
        +b\frac{Z_1^5Z_2^3}{M_5^6}
        +d\frac{Z_2^6}{M_5^4}
    \right) \, ,
    \label{eq:explicit_WCP}
\end{equation}
where $a$, $b$ and $d$ are real dimensionless coefficients by virtue of CP invariance.

A supersymmetric vacuum with $\langle S\rangle=0$ is obtained by imposing the $F$-term condition,
\begin{equation}
    a\frac{\langle Z_1\rangle^{10}}{M_5^8}
    +b\frac{\langle Z_1\rangle^5
        \langle Z_2\rangle^3}{M_5^6}
    +d\frac{\langle Z_2\rangle^6}{M_5^4}
    =0 \, .
    \label{eq:SCPV_Fflatness}
\end{equation}
Introducing the gauge-invariant ratio,
\begin{equation}
    x\equiv
    \frac{M_5^2\langle Z_2\rangle^3}
    {\langle Z_1\rangle^5} \, ,
\end{equation}
Eq.~\eqref{eq:SCPV_Fflatness} reduces to
\begin{equation}
    a+bx+dx^2=0 \, .
\end{equation}
For $b^2<4ad$, the two solutions are complex conjugates of each other,
\begin{equation}
    x=\frac{-b\pm i\sqrt{4ad-b^2}}{2d} \, .
    \label{eq:SCPV_complex_solution}
\end{equation}
Since $x$ is invariant under the horizontal $U(1)_F$ symmetry, its complex phase cannot be removed by a $U(1)_F$ transformation. The selection of either of the two vacua therefore leads to SCPV. Parametrizing the flavon VEVs as
\begin{equation}
    \langle Z_1\rangle=\lambda_1 M_5 \, ,
    \qquad
    \langle Z_2\rangle=\lambda_2 M_5 e^{i\beta} \, ,
\end{equation}
and taking $a,d>0$ without loss of generality, Eq.~\eqref{eq:SCPV_complex_solution} gives
\begin{equation}
    \frac{\lambda_2^3}{\lambda_1^5}
    =\sqrt{\frac{a}{d}} \, ,
    \qquad
    \cos(3\beta)=-\frac{b}{2\sqrt{ad}} \, .
    \label{eq:SCPV_vev_relation}
\end{equation}
For instance, taking $a=d$ and $b=0$ yields $\lambda_2=\lambda_1^{5/3}$ and $3\beta=\pm\pi/2$ modulo $2\pi$. The resulting complex flavon VEVs allow for a nonvanishing CKM phase through the $(1,3)$ entries of the Yukawa matrices, while their determinants remain real.

The overall scale of the flavon VEVs is fixed by the $D$-term condition. In the global SUSY limit, we introduce a Fayet-Iliopoulos (FI) term for the horizontal $U(1)_F$ symmetry, leading to the $D$-term potential,
\begin{equation}
    V_D=\frac{g_F^2}{2}
    \left(
        3|Z_1|^2+5|Z_2|^2-30|S|^2-\xi
    \right)^2 \, ,
\end{equation}
where $g_F$ is the horizontal gauge coupling and $\xi$ is a positive parameter of mass dimension two. Along $S=0$, the $D$-term condition reads
\begin{equation}
    3\lambda_1^2+5\lambda_2^2
    =\frac{\xi}{M_5^2} \, .
    \label{eq:SCPV_Dflatness}
\end{equation}
Together with Eq.~\eqref{eq:SCPV_vev_relation},
this condition determines the magnitudes of the
flavon VEVs.
The resulting CP-violating vacuum satisfies
\begin{equation}
    \langle F_S\rangle
    =\langle F_{Z_1}\rangle
    =\langle F_{Z_2}\rangle
    =\langle D_F\rangle=0 \, ,
    \qquad
    \langle W_{\rm CP}\rangle=0 \, .
\end{equation}

We next examine the mass spectrum around the
supersymmetric vacuum.
Assuming canonical K\"ahler terms,
two chiral supermultiplets acquire a common supersymmetric mass,
\begin{equation}
    m_{\rm CP}^2
    =M_5^2(4ad-b^2)
    \left(
        \frac{25a}{d}\lambda_1^{18}
        +9\lambda_1^{10}\lambda_2^4
    \right) \, .
    \label{eq:SCPV_mass_general}
\end{equation}
The remaining chiral supermultiplet is absorbed into the massive $U(1)_F$ vector supermultiplet through the supersymmetric Higgs mechanism. The mass of the vector supermultiplet is given by
\begin{equation}
    m_{V_F}^2
    =2g_F^2M_5^2
    \left(
        9\lambda_1^2+25\lambda_2^2
    \right) \, .
\end{equation}
There are no remaining flat directions around the CP-violating vacuum.

Note that the supersymmetric mass of the chiral supermultiplets is suppressed relative to the flavon VEVs due to the higher-dimensional nature of the superpotential. Nevertheless, it can be sufficiently large for the SUSY-breaking effects to be treated as perturbations. For simplicity, let us take $b=0$, for which Eq.~\eqref{eq:SCPV_mass_general} reduces to
\begin{equation}
    m_{\rm CP}^2
    =M_5^2\left(
        100a^2\lambda_1^{18}
        +36d^2\lambda_2^{10}
    \right) \, .
    \label{eq:SCPV_mass_simple}
\end{equation}
On the other hand, following the discussion in Sec.~\ref{subsec:high}, the contribution to the strong CP phase from higher-dimensional operators is estimated as
\begin{equation}
    |\delta\bar{\theta}_{\rm high}|
    \sim 3\lambda_1^5\lambda_2^3
    =3\sqrt{\frac{a}{d}}\lambda_1^{10} \, .
    \label{eq:SCPV_theta_high}
\end{equation}
As an illustrative parameter choice, we take
\begin{equation}
    M_5=3\times10^{16}\ {\rm GeV} \, ,
    \qquad
    a=3 \, ,
    \qquad
    d=0.1 \, ,
    \qquad
    b=0 \, ,
    \qquad
    \lambda_1=0.07558 \, .
\end{equation}
The $F$- and $D$-term conditions then give
\begin{equation}
    \lambda_2\simeq0.02382 \, ,
    \qquad
    \sqrt{\xi}\simeq4.24\times10^{15}\ {\rm GeV} \, ,
\end{equation}
and the supersymmetric mass of the chiral
supermultiplets is estimated as
\begin{equation}
    m_{\rm CP}\simeq1.56\times10^8\ {\rm GeV} \, .
\end{equation}
The corresponding contribution to the strong CP
phase is
\begin{equation}
    |\delta\bar{\theta}_{\rm high}|
    \sim 10^{-10} \, ,
\end{equation}
which satisfies the experimental bound. The supersymmetric mass is much larger than the compensator $F$-term in our split SUSY framework. The validity of treating SUSY breaking as a perturbation further requires the soft masses in the CP-violating sector, generated through its couplings to the SUSY-breaking sector, to be sufficiently smaller than $m_{\rm CP}$.

The introduction of a constant FI term in supergravity may face consistency issues
\cite{Binetruy:2004hh,Komargodski:2009pc}.
One possible way to circumvent these issues is to consider a field-dependent FI term
\cite{Binetruy:2004hh,Wieck:2014xxa}.
A detailed realization of the FI sector in supergravity is beyond the scope of the present work.

\section{Reproducing the Yukawa matrices}
\label{app:yukawa}

In this appendix, we present an explicit benchmark parameter set that reproduces the observed quark masses, CKM mixing angles and CP-violating phase. We focus on the upper-triangular Yukawa matrices
introduced in Example~1 of Sec.~\ref{example1},
\begin{equation}
Y^q =
\begin{pmatrix}
c_{11}^q & a_{12}^q\lambda_1^3 &
a_{13}^q\lambda_1^5+b_{13}^q\lambda_2^3 e^{3i\beta}\\
0 & c_{22}^q & a_{23}^q\lambda_1^2\\
0 & 0 & c_{33}^q
\end{pmatrix},
\qquad q=u,d,
\end{equation}
where all the coefficients are real by virtue of CP invariance, and the phase $\beta$ originating from the complex flavon VEV is the sole source of CP violation in the Yukawa sector. The Yukawa eigenvalues and the left-handed quark mixing matrices $U_q$ are obtained by diagonalizing the Hermitian matrices $(Y^q)^\dagger Y^q$,
\begin{equation}
U_q^\dagger (Y^q)^\dagger Y^q U_q
= \mathrm{diag}(y_{q_1}^2,y_{q_2}^2,y_{q_3}^2) \, ,
\end{equation}
where $y_{q_i}$ are the physical Yukawa couplings. The CKM matrix is then given by $V_{\rm CKM}=U_u^\dagger U_d$.
For the numerical analysis, we take
\begin{equation}
\lambda_1=0.07558 \, ,\qquad
\lambda_2=0.02382 \, ,\qquad
\tan\beta_H=\frac{v_u}{v_d}=1.1\,.
\end{equation}
The flavon VEV parameters $\lambda_{1,2}$ are obtained from the explicit realization of SCPV in appendix~\ref{app:SCPV} and satisfy the constraint $|\delta\bar{\theta}_{\rm high}|<10^{-10}$.
The value of $\tan\beta_H$ is chosen to reproduce the
observed Higgs boson mass, as shown in Fig.~\ref{fig:h}.

The numerical fit is performed at the electroweak scale $M_Z$. The quark masses are taken from Ref.~\cite{ParticleDataGroup:2026mpi} and evolved to $M_Z$ using the three-loop QCD RG equations. The corresponding SM Yukawa couplings, defined by $y_q^{\rm SM}=\sqrt{2}\,m_q/v$, are related to the MSSM Yukawa couplings through the tree-level relations,
\begin{equation}
Y^u_{\rm MSSM}=\frac{Y^u_{\rm SM}}{\sin\beta_H} \, ,
\qquad
Y^d_{\rm MSSM}=\frac{Y^d_{\rm SM}}{\cos\beta_H} \, .
\end{equation}
The fitted value of the CP-violating phase is $\beta=1.570890\simeq\pi/2$. The fitted values of the real coefficients are presented in Table~\ref{tab:yukawa}. The diagonal entries are arranged in descending order, $c_{11}^q>c_{22}^q>c_{33}^q$~\footnote{If we adopt the descending-order convention, the expression of Eq.~\eqref{eq:theta_m_d} should be modified to $\delta\bar\theta_d^m
    \sim
    \frac{\alpha_s}{4\pi}
    \frac{M_{\tilde g}|\mu|\tan\beta_H}
    {m_{\rm soft}^6}
    {\rm Im}\left[
    \bigl[(y^d)^{-1}\bigr]_{33}
    (\delta m_{\tilde{\bar d}}^2)_{31}
    (y^d)_{12}
    (\delta m_{\tilde Q}^2)_{23}
    \right]$. This modification merely reflects a different ordering convention and does not affect the final result.}, for both $q=u,d$. This ordering allows the observed CKM matrix to be reproduced without introducing large hierarchies among the off-diagonal coefficients. To reduce the number of free parameters in the numerical fit, we fix $a_{13}^u=a_{13}^d=1$. The resulting Yukawa matrices reproduce the observed quark masses, CKM mixing angles, and CP-violating phase while maintaining real determinants.

\begin{table}[!t]
\centering
\caption{Fitted values of the coefficients in the up- and down-type Yukawa matrices.}
\label{tab:yukawa}
\begin{tabular}{@{}lr|lr@{}}
\toprule
\multicolumn{2}{c|}{Up-type} & \multicolumn{2}{c}{Down-type} \\
Parameter & Value & Parameter & Value \\
\midrule
$c_{11}^u$ & $1.33065$
& $c_{11}^d$ & $2.44647\times10^{-2}$ \\

$c_{22}^u$ & $4.95213\times10^{-3}$
& $c_{22}^d$ & $4.55414\times10^{-4}$ \\

$c_{33}^u$ & $9.74059\times10^{-6}$
& $c_{33}^d$ & $2.37376\times10^{-5}$ \\

$a_{12}^u$ & $-3.31442$
& $a_{12}^d$ & $-2.43420$ \\

$a_{13}^u$ & $1$ (fixed)
& $a_{13}^d$ & $1$ (fixed) \\

$b_{13}^u$ & $6.04648$
& $b_{13}^d$ & $-6.04638$ \\

$a_{23}^u$ & $0.02996$
& $a_{23}^d$ & $-0.01548$ \\
\bottomrule
\end{tabular}
\end{table}

The coefficients in Table~\ref{tab:yukawa} are defined for the MSSM Yukawa matrices at the electroweak scale $M_Z$, whereas the Yukawa textures originate at the fundamental scale $M_5$. Two effects account for the relatively large values of $b_{13}^{u,d}$ at $M_Z$. First, the tree-level relations between the SM and MSSM Yukawa couplings introduce enhancement factors of $1/\sin\beta_H$ and $1/\cos\beta_H$ for the up- and down-type Yukawa matrices, respectively. The corresponding coefficients in the SM normalization are $b_{13}^u\sin\beta_H\simeq4.5, b_{13}^d\cos\beta_H\simeq4.1$.
Second, the RG evolution enhances the Yukawa couplings from $M_5$ to $M_Z$. Our numerical analysis based on the one-loop RG equations for the full Yukawa matrices shows that the down-type coefficients are enhanced by a factor of approximately $1.9$. The relatively large value of $b_{13}^d$ at $M_Z$ thus corresponds to $b_{13}^d\simeq2.1$ at $M_5$. Once the matching factors and RG evolution are taken into account, the observed quark masses and CKM matrix can be reproduced with off-diagonal coefficients of order unity at the scale where the Yukawa textures are generated.

\begin{table}[!t]
\centering
\caption{Comparison of the fitted values with the observed values.}
\label{tab:compare}
\begin{tabular}{@{}lcc@{}}
\toprule
Observable & Observed & Fit \\
\midrule
$m_u(M_Z)$ [GeV] & $1.254\times10^{-3}$ & $1.254\times10^{-3}$ \\
$m_c(M_Z)$ [GeV] & $0.6383$ & $0.6383$ \\
$m_t(M_Z)$ [GeV] & $171.42$ & $171.42$ \\
$m_d(M_Z)$ [GeV] & $2.729\times10^{-3}$ & $2.729\times10^{-3}$ \\
$m_s(M_Z)$ [GeV] & $5.429\times10^{-2}$ & $5.429\times10^{-2}$ \\
$m_b(M_Z)$ [GeV] & $2.868$ & $2.868$ \\
\midrule
$s_{12}$ & $0.22501$ & $0.22501$ \\
$s_{23}$ & $0.04183$ & $0.04183$ \\
$s_{13}$ & $0.003732$ & $0.003732$ \\
$\delta_{\rm CKM}$ [rad] & $1.147$ & $1.147$ \\
$J_{\rm CKM}$ & $3.117\times10^{-5}$ & $3.117\times10^{-5}$ \\
\midrule
$|V_{td}|$ & $0.00858$ & $0.00858$ \\
$|V_{ts}|$ & $0.0411$ & $0.0411$ \\
\bottomrule
\end{tabular}
\end{table}

With the fitted parameters, the Yukawa matrices take the form,
\begin{equation}
Y^u\simeq
\begin{pmatrix}
1.33065
&
-1.43096\times10^{-3}
&
2.48928\times10^{-6}-8.17199\times10^{-5}i
\\
0&4.95213\times10^{-3}&1.71131\times10^{-4}\\
0&0&9.74059\times10^{-6}
\end{pmatrix},
\end{equation}
and
\begin{equation}
Y^d\simeq
\begin{pmatrix}
2.44647\times10^{-2}
&
-1.05094\times10^{-3}
&
2.44319\times10^{-6}+8.17186\times10^{-5}i
\\
0&4.55414\times10^{-4}&-8.84260\times10^{-5}\\
0&0&2.37376\times10^{-5}
\end{pmatrix}.
\end{equation}
The magnitudes of the corresponding CKM matrix elements are
\begin{equation}
|V_{\mathrm{CKM}}|\simeq
\begin{pmatrix}
0.974350&0.225008&0.003732\\
0.224876&0.973489&0.041830\\
0.008583&0.041109&0.999118
\end{pmatrix}.
\end{equation}
Table~\ref{tab:compare} compares the fitted values with the experimental inputs. The six quark Yukawa eigenvalues, the three CKM mixing angles, and the Jarlskog invariant are reproduced with a relative accuracy better than $10^{-9}$. The fit reproduces the CKM phase $\delta=1.147$, with $|V_{td}|$ used to resolve the ambiguity in $\delta$. This benchmark demonstrates that the Yukawa textures of Example~1 can accommodate the observed quark masses and the full CKM mixing structure while preserving the reality of the Yukawa determinants.

\bibliography{reference}
\bibliographystyle{JHEP}

\end{document}